# Designing for Sonic Beauty: Event-Conserving Sonification through Harmonic Optimization

Yuji Ikegaya[1,2,3,*]

[1] Graduate School of Pharmaceutical Sciences, The University of Tokyo, Tokyo 113-0033, Japan

[2] Center for Information and Neural Networks, National Institute of Information and Communications Technology, Suita City, Osaka, 565-0871, Japan

[3] Institute for AI and Beyond, The University of Tokyo, Tokyo 113-0033, Japan

[*]To whom correspondence should be addressed:
Yuji Ikegaya, Ph.D.
Laboratory of Chemical Pharmacology,
Graduate School of Pharmaceutical Sciences,
The University of Tokyo,
7-3-1 Hongo, Bunkyo-ku, Tokyo 113-0033, Japan
E-mail: yuji@ikegaya.jp

# Abstract

Can the event rhythms of everyday life and nature become sounds that people find beautiful? To demonstrate how mathematical sound design can enhance the aesthetic appeal of event-based sonification, I propose event-conserving harmonic optimization (ECHO). ECHO assigns pitches by evaluating the harmonic properties of complete chords across an entire recorded sequence and subsequently shapes loudness and repeated attacks using reproducible expressive rules. Each selected event is rendered as a note, thereby preserving category identity and relative timing. Demonstrations transform purchases, urban transport, neuronal firing, earthquakes, and astronomical X-ray detections into extended musical textures. In a blinded online comparison of three fixed excerpts, 453 participants who completed the survey preferred optimized over matched random pitch assignments, with 63.6% versus 19.4% selecting the optimized versions as more beautiful and 70.2% versus 19.0% judging them more pleasant. Personal listening preference likewise favored optimization. Thus, ECHO provides a reproducible framework for composing with event data while preserving event identity and relative timing.

# Introduction

Recorded events already contain rhythms: purchases recur, animals move, neurons fire and earthquakes cluster. Sonification can turn these patterns into musical material. The central challenge is to make their combinations rewarding to hear while retaining the temporal and categorical relationships that distinguish the source. A pitch chosen for one event category recurs in many different chords, and its musical effect depends on those changing contexts. This study develops a sequence-wide solution: preserve the prepared event structure, optimize the pitch relationships it generates, and evaluate the resulting listening experience. The claim is that an explicit mathematical design policy can improve perceived sonic beauty within this event-conserving framework. Mathematical and psychobiological approaches to aesthetics have a long history [1, 2]; the present aim is narrower, namely to make one set of harmonic commitments explicit and to test whether listeners prefer the sounds they produce.

The modern auditory-display community developed around the International Conference on Auditory Display, first held in 1992 [3, 4]. Subsequent work established reproducibility and systematic data–sound relationships as central concerns [5]. The Sonification Handbook consolidated approaches including parameter mapping, audification and model-based construction, alongside perceptual and interaction considerations [6, 7]. Parameter-mapping sonification, in which data values drive acoustic parameters, is the most widely used of these approaches and the one extended here [8]; Worrall [9] offers a recent design-oriented synthesis. These approaches provide different ways to organize the relationship between measured quantities and sound. My concern is specifically event-based parameter mapping: source occurrences become note onsets, and categorical marks identify recurring musical voices. Sonification has a substantial history in physiological and physical records, including EEG rhythms [10, 11], seismic activity [12, 13] and astronomical observations [14, 15], and environmental measurements have served as compositional material in their own right [16].

Aesthetic design has an established place in sonification. Vickers and Hogg [17] situated auditory displays in relation to musical and electroacoustic practice, connecting information with aesthetic experience. De Campo [18] proposed a design-space account that helps practitioners examine their design choices. Dubus and Bresin [19] documented the diversity of mapping strategies and opportunities to strengthen their evaluation. Barrass and Vickers [20] treat aesthetics as a design dimension in its own right, and Barrass [21] describes an aesthetic turn toward sonification as a social and cultural medium. Supper [22] examines how technical, musical and rhetorical choices construct sublime listening experiences and how public discourse positions sound in relation to scientific objectivity. Neuhoff [23] identifies perceptual and disciplinary obstacles to wider adoption and argues for clearer artistic and scientific design goals. Musically structured mappings have also been pursued directly, through data-to-music interfaces that impose musical structure models on incoming data [24] and through reflection on the relationship between sonification and music [25]. ECHO develops this tradition by expressing creative decisions as inspectable rules and connecting their implementation to a controlled listening comparison.

Two tensions are particularly relevant to event data. First, imposing a scale, meter or independently chosen chord progression can make an output recognizably musical while changing event identity, timing or occurrence. Such operations are legitimate artistic choices, but their informational consequences differ. Second, retaining those properties leaves a difficult assignment problem. A fixed pitch for one category participates in many different future and past combinations. Choosing it from a single local encounter ignores consequences elsewhere in the piece. An offline method can instead optimize one assignment over the complete prepared sequence, allowing the recorded pattern of co-occurrence to constrain the available harmonic organization. Related surveys situate algorithmic composition within a broader landscape of music-generation methods and functions [26, 27]. Here, the constraints come from recorded events rather than a learned style model.

Whole-chord context provides a promising basis for this design. Psychoacoustic accounts of consonance trace roughness to interactions between nearby partials [28, 29, 30]. Pitch-perception models describe the sensory organization of chords [31], while cognitive accounts examine internalized tonal hierarchies [32]. Harrison and Pearce [33] describe simultaneous consonance as a combination of interference, harmonicity and cultural experience, and McDermott et al. [34] document cultural variation in consonance preference. Familiar configurations such as dominant sevenths and minor-sixth chords can remain musically attractive even when constituent intervals contribute to interference. ECHO evaluates complete pitch-class sets against a chosen harmonic vocabulary and combines that assessment with a separate interference penalty. The vocabulary makes an aesthetic preference explicit and editable: it is a compositional resource for shaping the sound.

Higher order here refers specifically to interactions in the harmonic objective: the cost of a complete chord includes contributions beyond individual pitch classes and their pairs. This usage complements work by Kitaura et al. [35], who sonify higher-order statistical descriptors of structural magnetic resonance images, including bispectral information. In ECHO, the higher-order structure belongs to the sound-design criterion, and a Möbius expansion [36, 37] identifies it mathematically. In the language of higher-order networks, each simultaneous configuration is a hyperedge rather than a collection of pairwise links [38].

ECHO (Event-Conserving Harmonic Optimization) brings together event preservation, contextual harmony and reproducible expression in a compositional framework. A blinded comparison tests whether its pitch assignments improve beauty, pleasantness and personal listening preference relative to matched random assignments. Five source domains demonstrate the framework’s range, and 453 completed listening responses provide initial evidence linking the tested assignment policy to aesthetic experience. Parameters were developed through exploratory prototyping and fixed before the comparison stimuli were evaluated. Figure 1 introduces the event-conserving construction.

# Methods

## Event structure and the object of preservation

Represent a finite record as a marked counting measure $\mu$ [39]. A source event has time $t$ and mark $m$ in a domain-specific space. A fixed adapter $q$ assigns each retained mark to a category $c$. The prepared musical input $E$ covers a declared interval and subset of categories. Counting measures retain multiplicity, so coincident occurrences remain separate events. This representation accommodates stationary, nonstationary, dependent and independent event streams alike.

$$\mu = \sum_{k=1}^{N_0} \delta_{(t_k, m_k)}, \qquad \mathcal{E} = \sum_{k=1}^{N} \delta_{(t_k, c_k)}, \qquad c_k = q(m_k) \in \mathcal{C}. \tag{1}$$

E is the object preserved by the musical transformation. Source selection specifies its coverage, and the adapter specifies the distinctions represented by its categories. Source row identifiers, adapter definitions and untransformed marks are retained as side information when reconstruction of the fuller record is required. Preparation defines the musical material; sonification preserves that material while designing its presentation.

Let P be an admissible pitch palette, and let K be the number of allocated categories. The examples use at most 70 categories and the 88 equal-tempered piano pitches with MIDI numbers 21–108. The adjustable category budget controls sonic density and compositional range. A symbolic output M comprises onset u, pitch p and expressive attributes e, including velocity and spatial position. A renderer subsequently produces the waveform x.

$$M = \sum_{k=1}^{N} \delta_{(u_k, p_k, e_k)}, \qquad x = \mathcal{R}(M), \qquad \phi : \mathcal{C} \hookrightarrow \mathcal{P}, \quad K \leq |\mathcal{P}|. \tag{2}$$

The pitch assignment $\varphi$ is injective and constant throughout a rendering. Repeated occurrences of a category share a pitch, while distinct categories occupy distinct absolute pitches. Pitch encodes category identity; additional constraints can encode geographic proximity or energy ordering when an application calls for them.

## Structural preservation and conditional recovery

Let a denote the source interval origin, b introductory playback space, and v source seconds per playback second. Let $\pi$ remove expressive attributes while retaining note occurrences, onsets and pitches. The admissible class is defined by one affine time transformation and a pushforward identity:

$$h(t) = b + \frac{t - a}{v}, \quad v > 0, \qquad \pi M = (h \times \phi)_{\#} \mathcal{E}. \tag{3}$$

The pushforward transports each event to exactly one note occurrence. Before finite time discretization, it preserves event count, multiplicity, temporal order, simultaneity, category equality and ratios of nonzero time intervals. The same rule transports every finite collection of occurrences. Counts and correlations in specified windows remain comparable by transforming the windows and lags with the playback clock.

$$t_k = a + v(u_k - b), \qquad c_k = \phi^{-1}(p_k), \qquad |\hat{t}_k - t_k| \leq \frac{v\delta}{2}. \tag{4}$$

The first two expressions provide the symbolic inverse from the pitch map and timing metadata. The final inequality bounds source-time error when onsets are rounded to ticks of playback width $\delta$. The MIDI representation uses $\delta = 1/60{,}000$ s. Higher-precision event files and source row identifiers retain distinctions finer than that MIDI resolution.

The recoverable object is the prepared categorical record, represented symbolically together with its map and clock metadata. The waveform is its expressive presentation. Structural fidelity can therefore be checked symbolically, while perceptual effects are assessed through listening tests.

## Auditory load and the playback time scale

A common affine playback clock controls event density. For an input spanning source duration L with N retained events, active playback duration is L/v and mean attack density is vN/L. These identities couple source span, output duration and speed. The input interface supplies a time window within admissible observation coverage, and every prepared event in that window becomes a note.

$$T_{\mathrm{e}} = \frac{L}{v}, \quad \rho = \frac{N}{T_{\mathrm{e}}}, \quad B_{\Delta}(s) = \sum_{k} \mathbf{1}_{\{s-\Delta < u_k \leq s\}}, \quad L_{\tau}(s) = \sum_{u_k \leq s} e^{-(s-u_k)/\tau}. \tag{5}$$

B counts recent attacks, whereas L accumulates equal-strength reference decays. The software provides an adjustable automatic profile with mean density at no more than 3 attacks/s, the 95th percentile of B at no more than 3 for $\Delta = 0.25$ s, and the 95th percentile of L at no more than 8 for $\tau = 1.5$ s. Quantiles are calculated on a 20 ms playback grid. These design targets specify a spacious texture through reproducible attack and overlap statistics; they can be adjusted independently of the harmonic objective. Under a specified profile, the automatic clock is chosen by

$$v^{\star} = \max \{v \in \mathcal{V} :\ I_v \text{ admissible},\ \rho(v) \leq 3,\ Q_{.95}(B_{\Delta,v}) \leq 3,\ Q_{.95}(L_{\tau,v}) \leq 8\}. \tag{6}$$

The preferred set V contains compression factors and reciprocal slowdown denominators with one or two significant digits. The selected factor transforms onsets directly. Candidate factors are tested because changes in the input window can alter feasibility. For a fixed output duration and anchor, the automatic mode chooses the fastest feasible factor; an infeasible profile is reported explicitly. Exact coincidences are retained, and percentile constraints allow occasional high-load passages.

Source-specific preparation defines the input interval and categorical identities before sound design. The pitch budget and playback scale are configurable; the public recordings use the settings in Table 1. The optional context-selection procedure is described in the Supplementary Methods. The listening comparison uses the fixed excerpts specified in Methods, “Blinded listening comparison”.

## Overlapping events as harmonic configurations

For a support duration $\ell$, collect categories with at least one onset in the preceding interval. Their assigned pitches define an absolute-pitch configuration and a pitch-class set. Binary presence prevents repeated attacks in one category from multiplying its contribution to a chord-set assessment. Repetition counts remain available to the load and expressive calculations.

$$A_{\ell}(s) = \{c_k : s - \ell < u_k \leq s\}, \qquad S_{\ell}(s; \phi) = \{\phi(c) \bmod 12 : c \in A_{\ell}(s)\}. \tag{7}$$

An active category set forms a hyperedge [38] whose assigned tones are assessed together. The hyperedge represents potential acoustic coexistence in the designed sound. Supports of 0.32 and 1.5 s provide efficient views of recent attacks and longer overlap, respectively, while the renderer retains the piano samples’ available decays.

Let Vch be a vocabulary of chord pitch-class sets with nonnegative prior costs η. For a nonempty configuration with at least two pitch classes, define the mismatch to its best-fitting template as follows; silence and singleton sets receive zero.

$$H(S) = \min_{C \in \mathcal{V}_{\mathrm{ch}}} \left[ 3 \frac{|S \setminus C|}{\max(1, |S|)} + 0.45 \frac{|C \setminus S|}{|C|} + \eta_C \right], \qquad H(S) = 0 \ \text{ if } |S| \leq 1. \tag{8}$$

The first term penalizes tones outside a template, and the smaller missing-tone penalty admits incomplete voicings. Priors distinguish harmonic qualities while allowing movement across keys. The vocabulary contains 175 distinct transposed sets from triads, suspended chords, sevenths, sixths and selected added-note and ninth chords. Major and minor triads have prior zero; dominant sevenths and minor-sixth chords have prior 0.02. Complete C7 and Dm6 configurations consequently receive low chord cost, making contextual tolerance of their interval content an explicit design choice.

Because pitch classes form a 12-element universe, all 4,096 subset costs can be precomputed. The higher-order character can be established independently of the search procedure. Every set function has a unique Möbius expansion [36, 37]:

$$H(S) = \sum_{A \subseteq S} \gamma_A, \qquad \gamma_A = \sum_{B \subseteq A} (-1)^{|A|-|B|} H(B). \tag{9}$$

In the implemented table, the C-major triad has zero cost, each of its three two-note subsets has cost 0.15, and singleton costs are zero. Its third-order coefficient is therefore −0.45. This nonzero coefficient rules out a representation using only unary and pairwise terms on the original pitch-class indicators. It does not rule out reformulations with auxiliary variables.

## Sequence-wide pitch optimization

The chord energy is combined with a frequency-dependent interference proxy on absolute pitches. The proxy follows the partial-interaction models of Plomp and Levelt [28] and Sethares [30, 40]. It sums interactions between six idealized partials per tone, normalizes by the maximum value over the piano pitch table, and averages over active category pairs. This transparent approximation complements the chord vocabulary with an acoustic design term. Let $R\ell$ denote its average, and let angle brackets denote the mean on an 80 ms evaluation grid, including silent configurations.

$$\begin{aligned} J_\ell(\phi) &= \langle H(S_\ell(s; \phi)) + 0.30 R_\ell(s; \phi) \rangle_s, \\ J(\phi) &= 0.30 J_{.32} + 0.70 J_{1.5} + 0.12 J_M + 0.08 J_G. \end{aligned} \tag{10}$$

JM encourages continuity between adjacent events separated by 0.04–1.2 s by penalizing large absolute pitch differences. JG controls extreme register in proportion to category usage. With d the absolute semitone difference, fc the fraction of events in category c and $[z]+ = \max(z,0)$, the component costs are:

$$
\begin{aligned}
\ell_M(d) &= \frac{d}{12} + \frac{1}{2}\left(\frac{[d-7]_+}{12}\right)^2, \\
J_G &= \sum_c f_c \left[ \left(\frac{[48-p_c]_+}{12}\right)^2 + \left(\frac{[p_c-80]_+}{12}\right)^2 + 0.15\left(\frac{p_c-64}{24}\right)^2 \right], \quad p_c = \phi(c).
\end{aligned}
\tag{11}
$$

The search space consists of all injective assignments. Each candidate is evaluated across the entire prepared piece, bringing local coexistence and event adjacency into one sequence-wide objective:

$$
\widehat{\phi} \approx \underset{\phi:\mathcal{C}\hookrightarrow\mathcal{P}}{\arg\min}\, J(\phi), \qquad |\Phi| = \frac{|\mathcal{P}|!}{(|\mathcal{P}|-K)!}. \tag{12}
$$

Three simulated-annealing runs [41] use seeds 1701, 1723 and 1741, with 14,000 proposals each. A proposal swaps two assigned pitches with probability 0.68; otherwise it replaces an assigned pitch with an unused key. Downhill moves are accepted, and uphill moves are accepted with probability $\exp(-\Delta J/T)$. Temperature decreases geometrically from 0.010 to 0.000030. The best evaluated mapping across runs is retained. Precomputed pitch-class costs, updates confined to affected contexts, and exact aggregation of repeated category configurations reduce repeated computation.

Seed sensitivity was assessed on the public synthetic example using 24 independent optimization seeds and 14,000 proposals per seed, varying both initialization and the subsequent search path. For maps $a$ and $b$ over $K$ categories, exact-pitch agreement was $K^{-1}\Sigma_c 1\{a_c = b_c\}$; pitch-class agreement replaced equality by congruence modulo 12. Transposition-adjusted agreement maximized the latter quantity over the 12 common pitch-class shifts. The three prespecified seeds were also rerun with a 56,000-proposal schedule to assess a larger search budget (Supplementary Fig. S1).

For 70 categories and 88 pitches, the space contains approximately $2.9 \times 10^{118}$ injective assignments. Simulated annealing makes this large compositional search practical by exploring a fixed weighted criterion and retaining the best mapping encountered. Assignment optimization offers the broader algorithmic context [42]. The specified seeds, proposal schedule and objective make the selected result reproducible and its sensitivity measurable.

## Event-conserving expressive dynamics

The author admits an expressive transformation only if it leaves the projection onto onset, pitch and occurrence multiplicity unchanged. This condition is closed under composition, making it possible to add an expressive operation while checking its structural consequences independently of the complete renderer.

$$
\pi\mathcal{H}_{\psi}(M) = \pi M, \qquad \pi(\mathcal{H}_{\psi_2} \circ \mathcal{H}_{\psi_1})(M) = \pi M. \tag{13}
$$

The dynamics combine slow phrase variation, local event-density modulation, correlated touch variation within a category, a fixed category bias, recovery following silence, burst attenuation and register attenuation. One event in each 45 ms onset bin receives a small foreground accent while retaining its original onset. PCG64 seeds are fixed and recorded for each rendering. The Supplementary Methods provide the numerical construction.

To moderate rapid retriggering, let $\Delta e$ be the playback interval since the preceding event in the same category. A causal memory accumulates preceding attacks with a 0.70 s decay. A separate crowding count $ne$ includes all events within ±0.20 s of an onset and is therefore an offline, locally anticipatory measure.

$$\mu_1 = 0, \qquad \mu_e = (\mu_{e-1} + 1)e^{-\Delta_e/0.70}, \qquad a_e = \frac{(1 + 0.15[n_e - 3]_+)^{-1/2}}{1 + 1.5\mu_e}. \tag{14}$$

Given a bounded base velocity $V^{(0)}$, the softened value is:

$$V_e^{\text{soft}} = \text{clip}_{[18,78]}\left(\text{round}\left[0.87V_e^{(0)}a_e^{1/1.8}\right]\right). \tag{15}$$

The exponent compensates for the renderer’s velocity-to-amplitude power of 1.8 before clipping and rounding. A smooth three-second entrance gain is then applied, with final velocities bounded to 18–78. The resulting history-dependent amplitude compression moderates recurrent attacks while maintaining a positive symbolic velocity floor; that floor also bounds the available attenuation in exceptionally dense passages.

Reproducible humanization gives repeated events varied presentation while retaining recorded timing. Computational performance research distinguishes systematic expressive structure from arbitrary perturbation [43, 44]; here, phrase-scale and local dynamics provide that structure on a fixed event clock. Sampled-piano demonstrations retain natural sample attacks. The listening stimuli use the additive sustained-tone renderer and repetition-dependent attack envelopes specified in Methods, “Blinded listening comparison”, linking their evaluation to that synthesis configuration.

## Piano rendering and the closing interval

The symbolic sequence requests acoustic piano, with nominal key gates of 0.32 s and earlier release when required before a repeated attack. Sustain remains engaged until the endpoint. Fifteen fixed stereo lanes use the non-percussion MIDI channels; pitch position determines a lane and its controller value. Each category therefore maintains a stable pitch and stereo balance throughout the piece.

The reference audio uses prerecorded Salamander Grand Piano samples by Alexander Holm, distributed through the Tone.js audio collection under CC BY 3.0 [45]. Pitches are obtained by resampling the nearest available minor-third anchor. The supplied sample layer is scaled in amplitude rather than switched among velocity-dependent timbres. Each sample retains its recorded stereo structure and complete available decay, with no imposed key-release damping, added artificial reverberation or separately synthesized sympathetic resonance. Stable stereo balance is applied to the two recorded channels.

$$x(s) = gF(s)\sum_{k=1}^{N}\left(\frac{V_k}{90}\right)^{1.8} D_k\, w_{p_k}(s - u_k). \tag{16}$$

Here $wp$ is the recorded, pitch-resampled stereo note kernel; $Dk$ applies fixed left–right balance; $F$ is an endpoint taper; and $g$ is recording gain. Onsets are rounded to the nearest 44.1 kHz audio sample. A constant gain is applied per recording, preserving relative event dynamics; its value and the measured RMS and peak levels are recorded with the rendering settings. Listening stimuli use the integrated-loudness target specified in Methods, “Blinded listening comparison”.

The public piano recordings last approximately 30 min and end with at least 10 s without additional note attacks. Sustain remains engaged through this interval, and a two-second half-cosine recording-gain taper provides a quiet endpoint. Masters use 44.1 kHz stereo audio, with 192 kbit/s MP3 listening copies.

## Origin of the neuronal recording used in the listening comparison

The neuronal input to the listening comparison was a single approximately 61-min extracellular recording from dorsal hippocampal CA1 in one male Long–Evans rat, obtained in the author’s laboratory at the Graduate School of Pharmaceutical Sciences, The University of Tokyo. The recording was repurposed from a separate laboratory study; no rats were sacrificed specifically for the present sonification study. The animal procedures were approved by the Animal Experiment Ethics Committee of the University of Tokyo (approval nos. P4-15 and A2025P009) and followed the University of Tokyo guidelines for the care and use of laboratory animals.

The rat was purchased from Japan SLC (Shizuoka, Japan) and was 10 weeks old and approximately 350 g at surgery. It was housed individually under a 12-h light/dark cycle, with lights off at 7:00 a.m. Two silicon probes (ASSY-116 E-1; Cambridge Neurotech, Cambridge, UK) were implanted bilaterally above the dorsal hippocampus under isoflurane anesthesia (0.5–2.5%), with buprenorphine analgesia (0.05 mg/kg, subcutaneously). After 7 days of recovery, food was restricted until body weight reached 85% of the preoperative value. The probes were advanced to the CA1 pyramidal cell layer, identified by sharp-wave ripples and unit activity.

Neural activity was recorded while the rat freely explored its home cage. Signals were acquired at 30 kHz using an Intan system, band-pass filtered at 300–6000 Hz and common-average referenced. Spikes were sorted using Kilosort 2 and manually curated in Phy based on waveform consistency, amplitude stability, cluster separation and refractory-period contamination (<0.5% of interspike intervals shorter than 2 ms). Trough-to-peak latency was measured on the channel with the largest mean spike amplitude. Units with latencies shorter than 0.5 ms were excluded as putative interneurons, leaving 168 putative pyramidal units; this waveform criterion does not establish cell identity. The complete sorted spike-time table contains 1,501,913 events and is publicly available together with the 264-event listening excerpt and pitch maps (Data availability). The public hippocampal YouTube demonstration uses the separate DANDI 000552 mouse dataset described in Results, “Five applications with distinct event semantics”.

## Blinded listening comparison

An anonymous bilingual Japanese–English web questionnaire asked adults to compare one 120-second pair drawn from neural spikes, earthquakes or X-ray detections. The source excerpts, optimized mapping and three predetermined random permutations per source were fixed before recruitment. Each random map permuted only the active optimized pitch inventory. Event onsets, multiplicities, per-event velocities, attack-envelope mixtures and spatial lanes were copied from the optimized rendering, isolating the categorical pitch permutation within each pair. The comparison evaluates pitch allocation under shared expressive choices. Neural, earthquake and X-ray excerpts contained 264, 266 and 312 notes, with source seconds per playback second of 1/60, 6000 and 1/100. The neural comparison uses the laboratory rat CA1 recording described in Methods, “Origin of the neuronal recording used in the listening comparison”.

The comparison renderer sums sustained tones with fundamental, second and third harmonic amplitudes 1, 0.105 and 0.023. Pitch-dependent exponential decay constants are clipped to 0.65–3 s. Attack envelopes with 60 and 190 ms constants are mixed according to same-category repetition memory, and ten fixed low-amplitude cross-channel delay taps supply a diffuse tail. Both conditions share this synthesis. A constant gain targets −23 LUFS with a −2 dBTP ceiling [46, 47] before 160 kbit/s MP3 encoding. Decoded files measured −23.45 to −23.44 LUFS and −9.72 to −4.37 dBTP; all were 120 s with no onset in the final 10 s. These synthetic stimuli are distinct from the sample-based piano listening demonstrations.

Allocation used permuted blocks of 18 covering three source domains, three random variants and two A/B placements. Participants saw A and B on one page with condition identities concealed. Seven response positions ran from A (1) through equal (4) to B (7). The questions asked which recording had a more beautiful sound, which sounded more pleasant to listen to, and which the participant would choose or listen to again. These define the three outcomes: beauty, pleasantness and personal preference. A response to the question about musical involvement was required. Respondents could select multiple categories: professional musician, playing music as a hobby, and frequent listener; the response ‘none’ was exclusive. Age group, gender, playback device, listening environment and reading language were optional.

The human listening study was approved by the Human Research Ethics Committee of the Graduate School of Pharmaceutical Sciences and Faculty of Pharmaceutical Sciences, The University of Tokyo (approval no.: 8-6). All methods were performed in accordance with the relevant guidelines and regulations, including the institutional guidelines of the Graduate School of Pharmaceutical Sciences, The University of Tokyo. Volunteers were recruited through the author’s X and Facebook accounts without compensation. Informed consent was obtained electronically from all participants before participation. Electronic consent described voluntary participation, use of aggregate results in papers and conference presentations, retention for ten years after publication, and a withdrawal code valid for 30 days. Responses were anonymous, with same-browser session deduplication, approximate playback-coverage tracking and records of method-link opening. Recruitment closed after 453 complete responses had been received in the questionnaire format analyzed here; all were included in the analysis. Participant-level responses are not publicly shared under the consent terms; only aggregate findings are reported in papers and conference presentations.

## Statistical estimands and source diagnostics

For a raw rating $r$, the signed comparison is $y = 4 - r$ when A is optimized and $y = r - 4$ otherwise. Positive values favor optimization and ties remain zero. We report the seven-category distribution and optimized/equal/random counts. Equal-domain mean coded scores and 95% percentile intervals use 20,000 participant resamples within source domain with seed 20260910 [48]. Exact two-sided sign tests condition on non-neutral responses; Holm correction [49] is applied separately to the three pooled outcomes and nine source-specific tests. The analyses were specified after data inspection and are exploratory. Responses are the replication units, with inference conditional on the three fixed excerpts.

For Figures 2B and 3A, the conditional optimized share is $n_+/(n_+ + n_-)$, where $n_+$ and $n_-$ count optimized and random choices. Ties remain visible in the all-response distribution. Pointwise 95% Clopper–Pearson exact binomial intervals [50] accompany exact two-sided tests of conditional probability 0.5. Holm correction uses the three pooled and nine source-specific outcome families specified above. Direct comparisons between sources and response factors use the separate models below.

Sensitivity analyses retain respondents with at least 90% playback coverage for both recordings, omit method-link viewers, or stratify by random variant and A/B placement. A supplementary linear model with separate domain intercepts, domain-specific placement effects and within-domain variant effects estimates a placement-balanced contrast in coded scores using HC3 standard errors [51]. These checks assess consistency under different inclusion and adjustment choices.

Exploratory heterogeneity tests examine eight factors: source excerpt, musical-role group, performer status, age group, gender, playback device, listening environment and A/B placement. Separate linear models for each outcome retain source-specific intercepts, placement effects and random-variant effects; each background factor enters separately. Source contrasts balance A/B and the three variants; the placement contrast weights sources equally. HC3 covariance matrices supply pointwise 95% intervals and omnibus Wald tests with chi-square reference distributions. Holm adjustment treats the 24 factor–outcome tests as one additional family. Estimands are differences in coded ordinal support (Figure 3B and Supplementary Fig. S2).

Musical roles are made exclusive by priority: professional, hobby performer, frequent listener only, then none of the listed activities. A separate performer indicator combines professional and hobby responses. Age is grouped as 18–39, 40–59 and 60+ years; gender compares woman with man, device compares speakers with headphones, and environment compares some noise with quiet. Each optional-variable contrast uses its applicable responses, with sample sizes reported separately. A descriptive $3 \times 3$ cross-tabulation pairs each respondent’s pleasantness and personal-preference choices, retaining optimized, equal and random categories. Percentages use the pleasantness-row denominator (Figure 2C).

Point-process diagnostics characterize the prepared event tables before musical category selection. Counts, exposure-based rates, inter-event intervals, CV, CV2 [52], local variation [53, 54], burstiness [55] and multiscale Fano factors use explicit observation support. Local interval statistics are calculated within observation episodes. Conditional renewal fits include right-censored final waits and are restricted to suitable clock precision and untied waiting times. Aggregate count traces supply autocorrelation, spectra and descriptive detrended-fluctuation diagnostics [56]. A chronological 70/30 split compares homogeneous Poisson, covariate Poisson and binned self-exciting Poisson models. Baselines include available trend, daily/weekly terms and, for the maze recording, position and speed. Exponential history scales are chosen on training data; held-out scores evaluate one-step predictions from observed past counts. The binned history model is a discrete-time approximation of a Hawkes process [57]. Time-rescaling checks [58] respect clock precision and observation gaps. Population avalanche [59] and coactivation summaries use stated bin widths and shared continuous observation support. Controls permute inter-event intervals within episodes and independently shuffle each entity’s bin counts within local 64-bin blocks (199 draws). Pairwise coactivation is compared across three bin widths. These diagnostics describe temporal organization, predictive history and sensitivity to local ordering; causal interpretation requires additional evidence.

### Computational assistance

The author used gpt-6-astra for software-development and data-analysis assistance and for proofreading the manuscript. The author checked the resulting analyses and text and retains responsibility for scientific interpretation.

## Results

### Five applications with distinct event semantics

One identity-preserving construction transforms purchases, taxi pickups, hippocampal spikes, earthquakes and X-ray detections into musical textures. Each domain contributes its own event semantics and temporal organization. The five applications share the harmonic objective and event-preservation condition, with source-specific pitch inventories and playback scales. Table 1 summarizes the public recordings.

Online Retail II contains 1,067,371 product rows across two worksheets [60]. Unifying invoice identifiers across sheets and excluding cancellations, ambiguous customer/time records and invoices without positively priced purchases gives 36,905 invoice events from 5,875 customers. One invoice is one event, irrespective of the number of product lines. The merchant clock has minute precision and no encoded timezone. NYC TLC Yellow Taxi records for January 2026 contain 3,724,889 trip rows [61]. The primary cleaning retains 3,679,049 pickups in 260 valid zones after excluding out-of-month pickups, invalid intervals and negative distance/fare/total values. Customer and pickup-zone identities define categories; the observations concern the supplied commercial logs, not complete personal activity.

The neural demonstration uses DANDI 000552, published version 0.230630.2304 [62], session e14_2m3_201121 from the study by Huszár et al. [63]. It contains 56 sorted units and 3,184,221 spikes over approximately 268 min. The supplied maze-position interval contains 275,925 spikes and defines the behavior-supported input. CA1 provenance is supplied by the source study; unit-level cell-type and quality labels are absent, so the units are not all labeled pyramidal neurons. Fifty-four units contribute notes to the public recording.

The earthquake input is the USGS global catalog for 2024 with magnitude at least 4, containing 14,175 events in the downloaded record [64]. Latitude and longitude are embedded on the unit sphere and partitioned into 70 computational geographic groups using spherical k-means [65]. These groups define the categorical identities retained by the pitch assignment.

The X-ray input is the cleaned NICER/XTI event list for observation 1200040101 of Sigma Geminorum, obtained from NASA HEASARC [66]. The file contains 291,739 events and 52 detector identifiers. Seventy contiguous groups are fitted to calibrated PI channels using a deterministic partition that approximately balances group counts without splitting equal PI values. The nominal energy relation is $0.01 \times$ PI keV, over the retained 0.2–15 keV range.

Categories represent energy bands, not detectors. Valid observation intervals are respected, and the event stream may include instrumental and background contributions.

The public recordings last approximately 30 min and contain 124.5–203.2 note attacks/min, averaged over the full output duration. Their source-to-playback ratios span compression and slowdown while preserving relative timing within each prepared event sequence (Table 1).

## Harmonic optimization and preservation checks

A fixed pitch assignment links category identity to musical register across each recording. The harmonic criterion adapts to the texture: sparse passages give greater relative influence to event adjacency and register, while overlapping categories engage the chord and interference terms.

The composite objective negotiates harmonic compatibility, interference, event-adjacent motion and register through fixed weights. ECHO provides a concrete way to manage competing compositional preferences. The listening comparison evaluates the resulting combined pitch-assignment policy; the Discussion develops a component-level follow-up.

Finite checks evaluate all 4,096 pitch-class sets under all 12 transpositions. The implemented chord table has zero rotation discrepancy, and reconstruction from its Möbius coefficients has maximum numerical error $4.44 \times 10^{-15}$. The C-major third-order coefficient is $-0.45$, while C7 and Dm6 each have cost 0.02. These checks verify the implemented set energy and its stated invariance.

MIDI checks confirm one note-on per prepared event, constant injective assignments, transformed timing within half a tick plus floating-point tolerance, and sustain held through the endpoint. Table 1 gives the event counts and active pitches of the public recordings. In the listening comparison, optimized and control sequences share event times and expressive values, so the paired conditions differ in pitch allocation.

## Search stability and diversity of pitch mappings

Seed analysis separates numerical stability from creative identity. On the public synthetic example of 579 events and 12 categories, 24 independent seeds produced objective values and category-to-pitch maps under the same 14,000-proposal schedule. Exact MIDI-pitch, pitch-class and transposition-adjusted agreements quantify how strongly the musical assignments resemble one another. Three prespecified seeds were rerun under a 56,000-proposal schedule to examine additional search.

Across the 24 searches, optimized $J$ had median 0.0992, range 0.0968–0.1038 and coefficient of variation 2.17%. Median pairwise agreement was 0% for exact MIDI pitch, 8.3% for pitch class and 25% after the best common transposition; the median Spearman correlation between category pitch ranks was 0.031. Substantially different mappings therefore achieved similar objective values. The best of the three prespecified 14,000-proposal searches was $J = 0.10047$, 3.79% above the best value among all 24 searches. Rerunning those three seeds with 56,000 proposals reduced their best value to 0.09357, a 6.86% improvement over their 14,000-proposal result (Supplementary Fig. S1). Thus, the 14,000-proposal budget left measurable room for objective improvement in this synthetic example; convergence of the listening-excerpt searches was not assessed.

## Listening outcomes and exploratory heterogeneity

There were 453 completed responses: 153 neural, 153 earthquake and 147 X-ray. Optimized audio appeared as A for 220 and as B for 233 responses. Random variants 1, 2 and 3 received 155, 147 and 151 responses. Musical involvement comprised 315 frequent listeners, 145 hobby performers, 17 professionals and 87 selecting none; the first three categories overlap. Median session duration was 303 s. For 340 responses, playback logs showed coverage of at least 90% of both recordings. No response was removed merely because listening was brief or the optimized version was disliked. Figures 2 and 3 present pooled, within-respondent and source-specific comparisons.

Across sources, 63.6% selected optimized audio for beauty, 70.2% for pleasantness and 58.3% for personal preference; corresponding random selections were 19.4%, 19.0% and 22.3%, with the remainder neutral (Figure 2). Equal-domain mean signed scores were 0.806 (95% bootstrap CI 0.678–0.935), 1.019 (0.879–1.156) and 0.703 (0.559–0.845). All three pooled exact sign tests remained below $p = 10^{-17}$ after Holm correction. Among non-neutral responses, optimized shares were 76.6%, 78.7% and 72.3%; these conditional proportions are distinct from percentages of all respondents.

Beauty counts (optimized/equal/random) were 111/18/24 for neural, 103/24/26 for earthquake and 74/35/38 for X-ray. Pleasantness counts were 125/4/24, 108/22/23 and 85/23/39. Personal-preference counts were 106/15/32, 91/39/23 and 67/34/46. After correction across nine source-specific tests, the preference for the optimized version remained statistically significant for beauty and pleasantness in the X-ray excerpt ($p = 0.00172$ and $0.000132$); the result for personal preference was weaker ($p = 0.0594$, above the 0.05 threshold). For all three excerpts, respondents therefore rated the optimized version as more beautiful and more pleasant, while personal preference showed greater variation.

Direct tests detected heterogeneity across the three fixed excerpts for beauty, pleasantness and personal preference (Holm-adjusted $p = 0.0109$, $0.000927$ and $0.00188$ within the 24-test family; Figure 3B). Compared with the neural excerpt, adjusted X-ray scores were lower by 0.625, 0.721 and 0.641 coded units, respectively. ECHO’s advantage varied in magnitude across the tested musical material.

Paired responses distinguish sonic comfort from listening choice. Of the 318 respondents who judged the optimized version more pleasant, 42 reported no preference between versions and 34 preferred the random version: 76 responses, or 23.9% (Figure 2C). Corresponding fractions were 23/125 for neural, 26/108 for earthquake and 27/85 for X-ray. Pleasantness and stated willingness to choose or hear a recording again therefore offer complementary targets for sound design.

Exclusive musical-role groups contained 17 professionals, 135 hobby performers, 214 frequent listeners only and 87 selecting none. With the first two groups combined, the proportions judging the optimized version more pleasant were 69.7% among performers ($n = 152$) and 70.4% among nonperformers ($n = 301$); the adjusted coded-score difference was $-0.005$ (95% HC3 interval $-0.318$ to $0.307$). Beauty support was 73.3%, 59.9% and 66.7% in the 18–39, 40–59 and 60+ groups ($n = 90$, $177$ and $48$). All musical-role, performer, age, gender, device and environment omnibus tests had adjusted $p \geq 0.221$ in the 24-test family (Supplementary Fig.

S2). Gender, device and environment contrasts included 305, 275 and 316 applicable responses, respectively.

Support persisted in the 340 responses with at least 90% coverage of both files: equal-domain means were 0.759, 1.004 and 0.662. Omitting the three respondents who opened the method link gave 0.813, 1.028 and 0.714. Mean scores remained positive in all three random-variant groups and both A/B placements. Domain/variant/placement adjustment gave means 0.803, 1.008 and 0.701, with HC3 95% intervals excluding zero. The optimized version was judged more pleasant in 63.2% of responses when it appeared as A and 76.8% when it appeared as B. The adjusted B-minus-A difference was 0.361 coded units (pointwise 95% HC3 interval 0.084–0.638; raw $p = 0.0105$; Holm-adjusted $p = 0.221$). The direction of the comparison was consistent across both A/B placements.

## Aesthetic gains across contrasting event structures

The source diagnostics reveal contrasting temporal structures. In held-out X-ray count bins of 0.2476 s, homogeneous-Poisson Pearson dispersion was 0.988 and residual lag-one correlation was $-0.016$; the added history term gave no held-out log-likelihood improvement. This supports a Poisson-like aggregate count description at the tested scale. Earthquakes at 7,720 s bins showed dispersion 1.304 and lag-one correlation 0.162, with a small held-out benefit from the history model. Neural and taxi aggregates showed much stronger departures even after the chosen baseline controls. The five applications offer distinct rhythmic material for a shared compositional method.

Improved beauty and pleasantness ratings for the X-ray excerpt are particularly informative: its parent record has approximately Poisson-like aggregate counts at the tested scale. This suggests that favorable pitch organization can enrich a finite event sequence even when the source lacks an overtly musical rhythm. ECHO makes the realized pattern of co-occurrence available to composition, connecting source-driven timing with deliberately shaped harmony.

## Listening demonstrations

Public piano demonstrations are available for all five source domains, each lasting approximately 30 min (Table 1):

Purchases — https://www.youtube.com/watch?v=Q_-_HertW8g

Taxi pickups — https://www.youtube.com/watch?v=ZGtz-p1TafI

Hippocampal CA1 neuronal spikes — https://www.youtube.com/watch?v=PBHteWFEvIs

Earthquakes — https://www.youtube.com/watch?v=0NS6ZAmfna8

X-ray events — https://www.youtube.com/watch?v=77u5rZPSshk

## Descriptive application to keyboard music

A supplementary descriptive application projects opening excerpts from 25 keyboard selections onto chord-template affinity $X$ and pitch-distribution continuity $Y$ (Figure 4). Their Spearman correlation of 0.220 shows that these coordinates capture partly distinct aspects of musical organization: Debussy’s Clair de lune combines moderate template affinity with high continuity, whereas Schoenberg’s Op.19 No.6 retains substantial continuity despite low affinity. These descriptors characterize the chosen harmonic vocabulary and aggregate pitch motion; their relationship to listeners’ aesthetic judgments was not tested. Detailed methods, coordinates, sensitivity analyses and pitch-permutation controls are provided in the Supplementary Information (Supplementary Table S1; Supplementary Figs. S3 and S4).

## Discussion

ECHO links explicit musical design to listener judgments while conserving the prepared event record. Across the three tested excerpts, optimized pitch assignments attracted more beauty, pleasantness and personal-preference choices than matched random assignments. Because event timing, the active pitch inventory and expressive attributes were shared within each comparison, the result supports the aesthetic value of the tested pitch-allocation policy. Whole-chord evaluation makes that policy inspectable: a category receives one stable pitch, but its cost depends on the combinations and transitions in which it participates. This connects systematic sonification with an explicit compositional choice [5, 17, 20].

The findings make selected aspects of sonic beauty operational without defining a universal beauty scale. Familiar chord families, equal temperament and the synthesis configuration locate the result within a particular aesthetic tradition. Musical aesthetic value can encompass beauty [67], emotion and preference [68], while distinctions between liking and wanting [69] and studies of music reward [70] provide related perspectives. In this experiment, almost one quarter of respondents who judged optimization more pleasant did not prefer it personally. Immediate comfort and the desire to hear a sound again therefore remain distinct design goals. Cultural variation in consonance preferences [34] and timbral effects [71] motivate testing other listeners, pitch systems and instruments.

The five applications illustrate how common musical rules can operate on different event semantics and temporal organizations. Favorable ratings for the X-ray excerpt are informative because its parent record had approximately Poisson-like aggregate counts at the tested scale. The result suggests that useful harmonic organization can be introduced even when a source lacks an overtly musical rhythm. It concerns the realized excerpt and the chosen categorical representation; Poisson-like timing alone does not establish that the mapping captures a universal law of auditory beauty. Source-dependent co-occurrences remain the material on which the sequence-wide objective acts.

Structural fidelity is exact at the level specified by the event model. The prepared categorical record can be recovered from the symbolic notes, pitch map and affine clock within MIDI timing precision; recovery of finer marks requires the accompanying source information. This does not imply recoverability from mixed audio or audibility of every event. Repetition-dependent attenuation preserves occurrences while reducing their acoustic prominence, a useful choice for sustained listening that may be unsuitable when burst magnitude is the analytical focus [22, 23]. Simple overlap estimates, a single piano sample layer and fixed stereo balance also limit perceptual control. The preservation condition provides a way to change these rendering choices without changing the represented events.

The listening evidence is conditional on three fixed excerpts, one optimized mapping per excerpt and three matched random permutations per source. Volunteer recruitment, predominantly Japanese-language participation and self-selected listening conditions constrain generalization. Same-browser deduplication and playback logs are imperfect indicators of unique, attentive participants; headphone screening was not applied [72]. A was played first in 441 responses and B in 10, with two unrecorded, so placement and listening order were coupled. Coded ordinal-score intervals do not calibrate perceptual distances, and nonsignificant subgroup tests do not establish equivalence, particularly for the 17 professional musicians. Multiple independently sampled excerpts and optimization runs are needed to test reliability beyond the evaluated realizations.

Future work should independently vary chord templates, interference, register and expression, then evaluate the resulting models on held-out excerpts and listeners. A whole-chord versus pairwise comparison would test the specific contribution of contextual harmonic valuation. Balanced sampling of event density, musical experience, timbre and listening order would identify when and for whom the benefit is largest. Evidence that source labels influence visual aesthetic judgments [73] also motivates neutral recruitment and controlled method disclosure in sonification studies. Alternative pitch vocabularies, richer models of melodic continuity, perceptual salience objectives and causal streaming implementations offer extensions of the same event-preservation framework.

ECHO thus provides a reproducible method for composing with event data and a testable connection between quantitative pitch organization and reported listening experience. Its contribution is to make aesthetic choices explicit, subject them to controlled comparison and preserve the temporal and categorical structure on which they operate.

## Acknowledgments

The author thanks UCI, NYC TLC, Huszár and colleagues and DANDI, the U.S. Geological Survey, NASA HEASARC, and the volunteer listeners. Alexander Holm supplied the Salamander piano samples. Nobuyoshi Matsumoto, Ryosuke Koike, and Ayako Ishigaki provided hippocampal recording data.

## Data availability

The laboratory-derived rat CA1 spike-time dataset analyzed in the neural listening comparison is publicly available in the ECHO repository at https://github.com/etangval/ECHO/tree/80b10e652b052a93114d5bf967f70f330211a984/datasets/rat_ca1_listening. The release contains the complete, unmodified spiketrain.csv table (168 units; 1,501,913 events), recording provenance, the exact 264-event listening excerpt and the optimized and three random pitch maps. It contains sorted spike times, not raw extracellular voltage recordings.

Public datasets used for the demonstrations are available from the UCI Machine Learning Repository (Online Retail II, https://doi.org/10.24432/C5CG6D), NYC TLC (Yellow Taxi, January 2026, https://www.nyc.gov/site/tlc/about/tlc-trip-record-data.page), DANDI (000552, version 0.230630.2304, session e14_2m3_201121, https://doi.org/10.48324/dandi.000552/0.230630.2304), USGS (2024 global earthquakes with magnitude ≥4, https://earthquake.usgs.gov/fdsnws/event/1/) and NASA HEASARC (NICER observation 1200040101,

https://heasarc.gsfc.nasa.gov/FTP/nicer/data/obs/2018_01/1200040101/). Source-specific preparation is described in Results, “Five applications with distinct event semantics”.

Individual human questionnaire responses are not publicly available because the participant consent terms permit reporting of aggregate findings in papers and conference presentations but do not authorize public release of participant-level records. These records are retained privately for ten years after publication. Aggregate listening counts and analysis outputs are available in the article, its Supplementary Information and the ECHO analysis supplement at https://github.com/etangval/ECHO/tree/80b10e652b052a93114d5bf967f70f330211a984/paper_analysis/sonic_beauty.

## Code availability

The domain-independent ECHO toolkit is publicly available under the MIT license at https://github.com/etangval/ECHO. It includes event adapters, auditory-load timing, higher-order pitch optimization, reproducible expression, stereo rendering, matched random controls, symbolic decoding, preservation checks and point-process and listening-analysis functions. Synthetic examples permit use without access to study observations. Piano samples are obtained separately under CC BY 3.0 with attribution.

The repository also contains the keyboard-analysis supplement: event tables, source information, descriptor implementation, extraction boundaries, parameters, permutation results and figure-generation code. These materials reproduce all 25 coordinate pairs and control summaries to floating-point tolerance. Seed-sensitivity results and pitch maps support the computational comparison in Results, “Search stability and diversity of pitch mappings”. Webern’s complete-movement results are supplied separately. Third-party editions retain their individual attribution and reuse conditions.

## Author Contributions

Yuji Ikegaya conceived and designed the study, acquired and analyzed the data with the recording assistance acknowledged above, implemented the software, and wrote and revised the manuscript.

## Competing Interests

The author declares no competing interests.

## Funding

This work was supported by JST ERATO (JPMJER1801), JST Moonshot R&D (JPMJMS2012), the Institute for AI and Beyond of the University of Tokyo, JSPS KAKENHI (22K21353), and AMED Brain/MINDS 2.0 (JP24wm0625207, JP24wm0625401, JP24wm0625502).

# References

[1] Birkhoff, G. D. *Aesthetic Measure* (Harvard University Press, 1933).

[2] Berlyne, D. E. *Aesthetics and Psychobiology* (Appleton-Century-Crofts, 1971).

[3] Kramer, G. (ed.) *Auditory Display: Sonification, Audification, and Auditory Interfaces* (Addison-Wesley, 1994).

[4] Kramer, G. et al. *Sonification Report: Status of the Field and Research Agenda* (International Community for Auditory Display, 1999).

[5] Hermann, T. Taxonomy and definitions for sonification and auditory display. In *Proceedings of the 14th International Conference on Auditory Display* https://www.icad.org/Proceedings/2008/Hermann2008.pdf (2008).

[6] Hermann, T., Hunt, A. & Neuhoff, J. G. (eds) *The Sonification Handbook* (Logos Verlag, 2011).

[7] Walker, B. N. & Nees, M. A. Theory of sonification. In *The Sonification Handbook* (eds Hermann, T., Hunt, A. & Neuhoff, J. G.) 9–39 (Logos Verlag, 2011).

[8] Grond, F. & Berger, J. Parameter mapping sonification. In *The Sonification Handbook* (eds Hermann, T., Hunt, A. & Neuhoff, J. G.) 363–397 (Logos Verlag, 2011).

[9] Worrall, D. *Sonification Design: From Data to Intelligible Soundfields* (Springer, 2019).

[10] Hermann, T. et al. Sonifications for EEG data analysis. In *Proceedings of the International Conference on Auditory Display* (2002).

[11] Baier, G., Hermann, T. & Stephani, U. Event-based sonification of EEG rhythms in real time. *Clin. Neurophysiol.* **118,** 1377–1386 (2007).

[12] Dombois, F. Using audification in planetary seismology. In *Proceedings of the International Conference on Auditory Display* (2001).

[13] Peng, Z., Aiken, C., Kilb, D., Shelly, D. R. & Enescu, B. Listening to the 2011 magnitude 9.0 Tohoku-Oki, Japan, earthquake. *Seismol. Res. Lett.* **83,** 287–293 (2012).

[14] Díaz-Merced, W. L. *Sound for the Exploration of Space Physics Data*. PhD thesis, University of Glasgow (2013).

[15] Zanella, A. et al. Sonification and sound design for astronomy research, education and public engagement. *Nat. Astron.* **6,** 1241–1248 (2022).

[16] Sturm, B. L. Pulse of an ocean: sonification of ocean buoy data. *Leonardo* **38,** 143–149 (2005).

[17] Vickers, P. & Hogg, B. Sonification abstraite/sonification concrète: an ‘aesthetic perspective space’ for classifying auditory displays in the ars musica domain. In *Proceedings of the 12th International Conference on Auditory Display* 210–216 (2006).

[18] de Campo, A. Toward a data sonification design space map. In *Proceedings of the International Conference on Auditory Display* https://hdl.handle.net/1853/50042 (2007).

[19] Dubus, G. & Bresin, R. A systematic review of mapping strategies for the sonification of physical quantities. *PLoS ONE* **8,** e82491 (2013).

[20] Barrass, S. & Vickers, P. Sonification design and aesthetics. In *The Sonification Handbook* (eds Hermann, T., Hunt, A. & Neuhoff, J. G.) 145–171 (Logos Verlag, 2011).

[21] Barrass, S. The aesthetic turn in sonification towards a social and cultural medium. *AI Soc.* **27,** 177–181 (2012).

[22] Supper, A. Sublime frequencies: the construction of sublime listening experiences in the sonification of scientific data. *Soc. Stud. Sci.* **44,** 34–58 (2014).

[23] Neuhoff, J. G. Is sonification doomed to fail? In *Proceedings of the International Conference on Auditory Display* https://doi.org/10.21785/icad2019.069 (2019).

[24] Tsuchiya, T., Freeman, J. & Lerner, L. W. Data-to-music API: real-time data-agnostic sonification with musical structure models. In *Proceedings of the International Conference on Auditory Display* (2015).

[25] Vickers, P. Sonification and music, music and sonification. In *The Routledge Companion to Sounding Art* (eds Cobussen, M., Meelberg, V. & Truax, B.) 135–144 (Routledge, 2016).

[26] Fernández, J. D. & Vico, F. AI methods in algorithmic composition: a comprehensive survey. *J. Artif. Intell. Res.* **48,** 513–582 (2013).

[27] Herremans, D., Chuan, C.-H. & Chew, E. A functional taxonomy of music generation systems. *ACM Comput. Surv.* **50,** 69 (2017).

[28] Plomp, R. & Levelt, W. J. M. Tonal consonance and critical bandwidth. *J. Acoust. Soc. Am.* **38,** 548–560 (1965).

[29] Hutchinson, W. & Knopoff, L. The acoustic component of Western consonance. *Interface* **7,** 1–29 (1978).

[30] Sethares, W. A. Local consonance and the relationship between timbre and scale. *J. Acoust. Soc. Am.* **94,** 1218–1228 (1993).

[31] Parncutt, R. *Harmony: A Psychoacoustical Approach* (Springer, 1989).

[32] Krumhansl, C. L. *Cognitive Foundations of Musical Pitch* (Oxford University Press, 1990).

[33] Harrison, P. M. C. & Pearce, M. T. Simultaneous consonance in music perception and composition. *Psychol. Rev.* **127,** 216–244 (2020).

[34] McDermott, J. H., Schultz, A. F., Undurraga, E. A. & Godoy, R. A. Indifference to dissonance in native Amazonians reveals cultural variation in music perception. *Nature* **535,** 547–550 (2016).

[35] Kitaura, F.-S. et al. Higher-order sonification of the human brain. *Sci. Rep.* **15,** 42309 (2025).

[36] Rota, G.-C. On the foundations of combinatorial theory I. Theory of Möbius functions. *Z. Wahrscheinlichkeitstheor. Verwandte Geb.* **2,** 340–368 (1964).

[37] Grabisch, M. *Set Functions, Games and Capacities in Decision Making* (Springer, 2016).

[38] Battiston, F. et al. Networks beyond pairwise interactions: structure and dynamics. *Phys. Rep.* **874,** 1–92 (2020).

[39] Daley, D. J. & Vere-Jones, D. *An Introduction to the Theory of Point Processes* Vol. 1, *Elementary Theory and Methods* 2nd edn (Springer, 2003).

[40] Sethares, W. A. *Tuning, Timbre, Spectrum, Scale* 2nd edn (Springer, 2005).

[41] Kirkpatrick, S., Gelatt, C. D. & Vecchi, M. P. Optimization by simulated annealing. *Science* **220,** 671–680 (1983).

[42] Burkard, R., Dell’Amico, M. & Martello, S. *Assignment Problems* (Society for Industrial and Applied Mathematics, 2009).

[43] Widmer, G. & Goebl, W. Computational models of expressive music performance: the state of the art. *J. New Music Res.* **33,** 203–216 (2004).

[44] Cancino-Chacón, C. E., Grachten, M., Goebl, W. & Widmer, G. Computational models of expressive music performance: a comprehensive and critical review. *Front. Digit. Humanit.* **5,** 25 (2018).

[45] Holm, A. Salamander grand piano. Sample collection distributed through Tone.js audio. https://github.com/Tonejs/audio/tree/master/salamander (n.d.).

[46] ITU-R. *Recommendation ITU-R BS.1770-4: Algorithms to Measure Audio Programme Loudness and True-Peak Audio Level* (International Telecommunication Union, 2015).

[47] EBU. *R 128: Loudness Normalisation and Permitted Maximum Level of Audio Signals* (European Broadcasting Union, 2020).

[48] Efron, B. & Tibshirani, R. J. *An Introduction to the Bootstrap* (Chapman & Hall, 1993).

[49] Holm, S. A simple sequentially rejective multiple test procedure. *Scand. J. Stat.* **6,** 65–70 (1979).

[50] Clopper, C. J. & Pearson, E. S. The use of confidence or fiducial limits illustrated in the case of the binomial. *Biometrika* **26,** 404–413 (1934).

[51] MacKinnon, J. G. & White, H. Some heteroskedasticity-consistent covariance matrix estimators with improved finite sample properties. *J. Econom.* **29,** 305–325 (1985).

[52] Holt, G. R., Softky, W. R., Koch, C. & Douglas, R. J. Comparison of discharge variability in vitro and in vivo in cat visual cortex neurons. *J. Neurophysiol.* **75,** 1806–1814 (1996).

[53] Shinomoto, S., Shima, K. & Tanji, J. Differences in spiking patterns among cortical neurons. *Neural Comput.* **15,** 2823–2842 (2003).

[54] Shinomoto, S. et al. Relating neuronal firing patterns to functional differentiation of cerebral cortex. *PLoS Comput. Biol.* **5,** e1000433 (2009).

[55] Goh, K.-I. & Barabási, A.-L. Burstiness and memory in complex systems. *EPL* **81,** 48002 (2008).

[56] Peng, C.-K. et al. Mosaic organization of DNA nucleotides. *Phys. Rev. E* **49,** 1685–1689 (1994).

[57] Hawkes, A. G. Spectra of some self-exciting and mutually exciting point processes. *Biometrika* **58,** 83–90 (1971).

[58] Brown, E. N., Barbieri, R., Ventura, V., Kass, R. E. & Frank, L. M. The time-rescaling theorem and its application to neural spike train data analysis. *Neural Comput.* **14,** 325–346 (2002).

[59] Beggs, J. M. & Plenz, D. Neuronal avalanches in neocortical circuits. *J. Neurosci.* **23,** 11167–11177 (2003).

[60] Chen, D. Online retail II. *UCI Machine Learning Repository* https://doi.org/10.24432/C5CG6D (2012).

[61] New York City Taxi and Limousine Commission. TLC trip record data: Yellow Taxi, January 2026. https://www.nyc.gov/site/tlc/about/tlc-trip-record-data.page (2026).

[62] Huszár, R., Zhang, Y., Blockus, H. & Buzsáki, G. Preconfigured dynamics in the hippocampus are guided by embryonic birthdate and rate of neurogenesis. *DANDI* 000552, version 0.230630.2304. https://doi.org/10.48324/dandi.000552/0.230630.2304 (2023).

[63] Huszár, R., Zhang, Y., Blockus, H. & Buzsáki, G. Preconfigured dynamics in the hippocampus are guided by embryonic birthdate and rate of neurogenesis. *Nat. Neurosci.* **25,** 1201–1212 (2022).

[64] U.S. Geological Survey. FDSN event web service. Earthquake Catalog API documentation. https://earthquake.usgs.gov/fdsnws/event/1/ (n.d.).

[65] Dhillon, I. S. & Modha, D. S. Concept decompositions for large sparse text data using clustering. *Mach. Learn.* **42,** 143–175 (2001).

[66] NASA HEASARC. NICER observation 1200040101. Cleaned XTI event data, ni1200040101_0mpu7_cl.evt.gz. https://heasarc.gsfc.nasa.gov/FTP/nicer/data/obs/2018_01/1200040101/xti/event_cl/ni1200040101_0mpu7_cl.evt.gz (n.d.).

[67] Istók, E. et al. Aesthetic responses to music: a questionnaire study. *Music. Sci.* **13,** 183–206 (2009).

[68] Brattico, E. & Pearce, M. The neuroaesthetics of music. *Psychol. Aesthet. Creat. Arts* **7,** 48–61 (2013).

[69] Berridge, K. C. & Kringelbach, M. L. Pleasure systems in the brain. *Neuron* **86,** 646–664 (2015).

[70] Salimpoor, V. N. et al. Interactions between the nucleus accumbens and auditory cortices predict music reward value. *Science* **340,** 216–219 (2013).

[71] Marjieh, R., Harrison, P. M. C., Lee, H., Deligiannaki, F. & Jacoby, N. Timbral effects on consonance disentangle psychoacoustic mechanisms and suggest perceptual origins for musical scales. *Nat. Commun.* **15,** 1482 (2024).

[72] Woods, K. J. P., Siegel, M. H., Traer, J. & McDermott, J. H. Headphone screening to facilitate web-based auditory experiments. *Atten. Percept. Psychophys.* **79,** 2064–2072 (2017).

[73] Kirk, U., Skov, M., Hulme, O., Christensen, M. S. & Zeki, S. Modulation of aesthetic value by semantic context: an fMRI study. *NeuroImage* **44,** 1125–1132 (2009).

**Table 1. Public piano demonstrations: note onsets, active pitches and playback scales.**

| Source | Note onsets | Active pitches | Source s / playback s |
| --- | --- | --- | --- |
| Purchases | 3,736 | 60 | 24,000 |
| Taxi pickups | 6,077 | 63 | 8 |
| Hippocampal CA1 neuronal spikes | 6,112 | 54 | 1/100 |
| Earthquakes | 3,746 | 60 | 5,200 |
| X-ray detections | 3,754 | 65 | 1/130 |

Recordings last 1,800 s, except hippocampal CA1 (1,805 s), and end with at least 10 s without additional note attacks. Ratios give source seconds per playback second: values greater than one indicate compression, and values below one indicate slowdown. The public demonstrations are separate from the three 120-s excerpts used in the listening comparison (Methods, “Blinded listening comparison”).

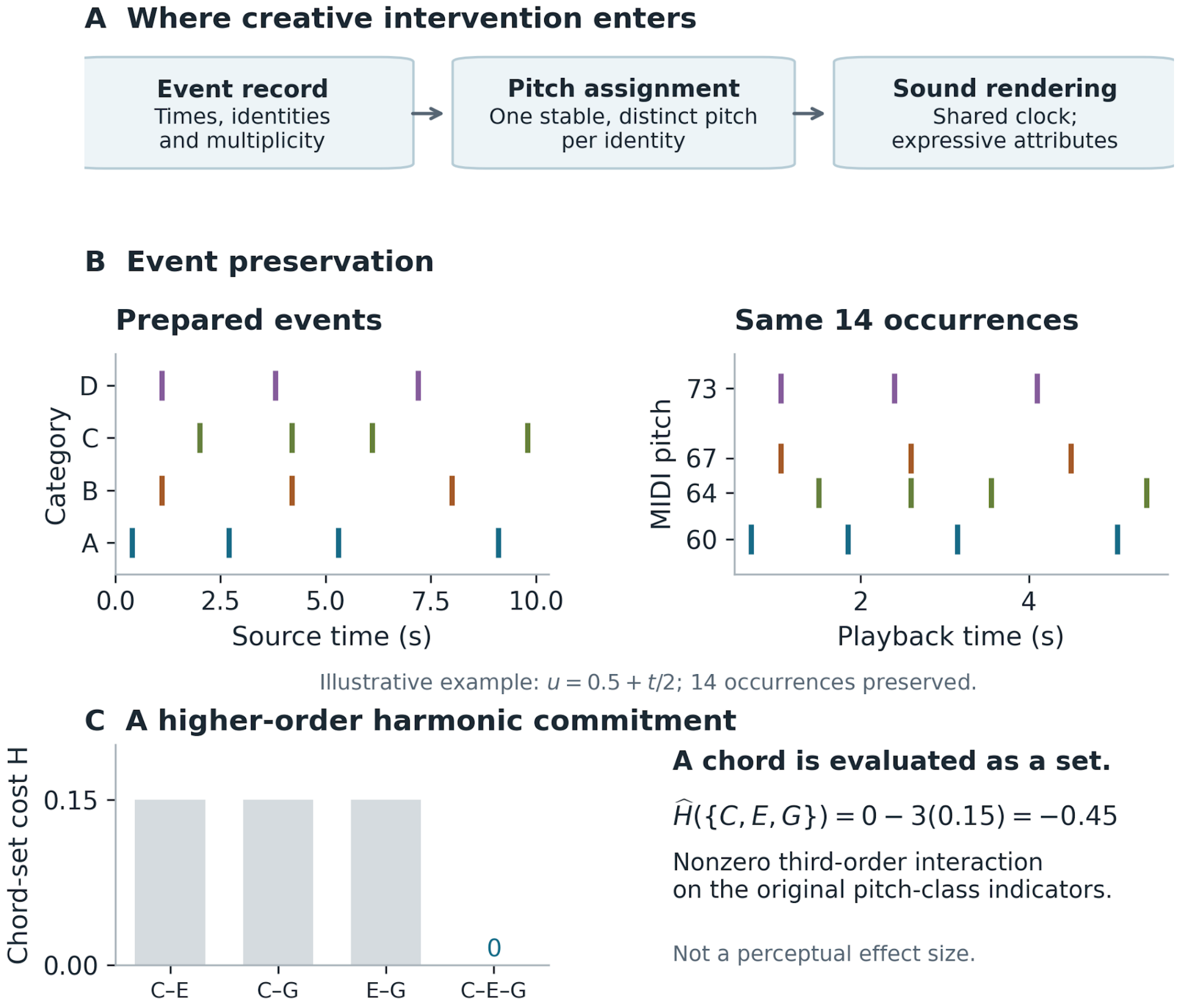

Figure 1. Composing with preserved event structure. (A) ECHO designs pitch relationships and expression while retaining prepared event occurrences. (B) A schematic four-category example illustrates the injective pitch map and common affine clock; colors track category identity. (C) The energy assigns cost 0.15 to each two-note subset of a C-major triad and zero to the complete triad and singletons. The third-order Möbius coefficient of −0.45 identifies the whole-chord contribution beyond unary and pairwise terms.

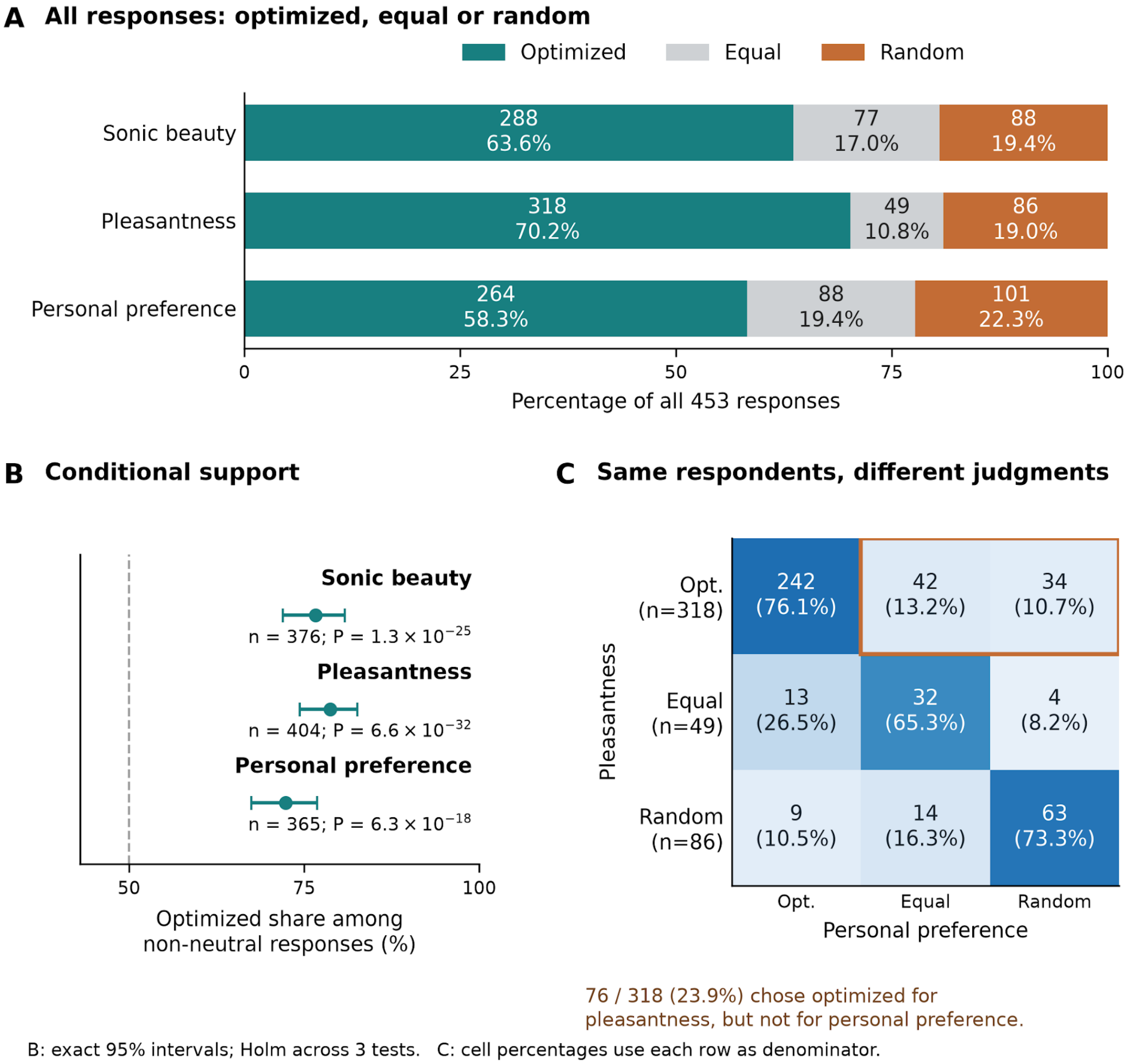

Figure 2. Optimized pitch assignments attract stronger aesthetic support. (A) Optimized/equal/random counts and percentages include all 453 responses. (B) Conditional optimized shares exclude ties ($n = 376$, 404 and 365); bars show pointwise 95% exact binomial intervals, with 0.5 as the dashed reference. Exact two-sided sign-test p values are Holm-adjusted across three outcomes. (C) Each respondent contributes to one pleasantness–preference cell; percentages use the row denominator. Outlined cells identify 76 of 318 respondents who judged the optimized version more pleasant but reported no preference between versions or preferred the random version, distinguishing comfort from stated listening choice. Results concern the three fixed excerpts.

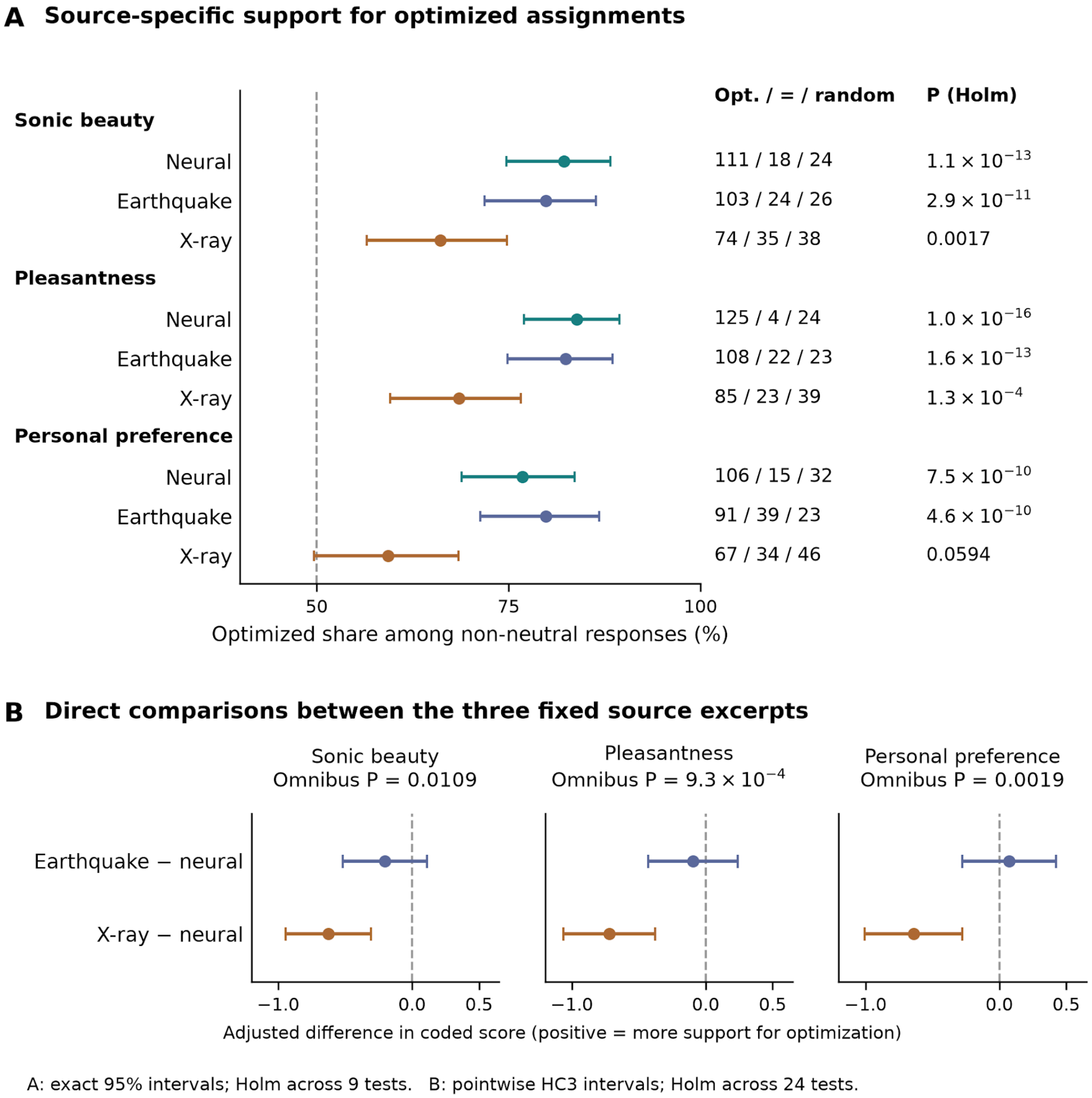

Figure 3. Aesthetic support varies across the three tested excerpts. (A) Conditional optimized shares with pointwise 95% exact intervals; counts retain optimized/equal/random responses. Sign-test p values use Holm correction across nine source–outcome tests. Each source contributes one excerpt (153 neural, 153 earthquake and 147 X-ray responses). (B) Direct differences in coded scores balance A/B placement and random variants; bars are pointwise 95% HC3 intervals. Omnibus source p values use the separate 24-test exploratory Holm family. Dashed references are 0.5 in A and zero in B. Panels report within-excerpt preference and between-excerpt contrasts, respectively.

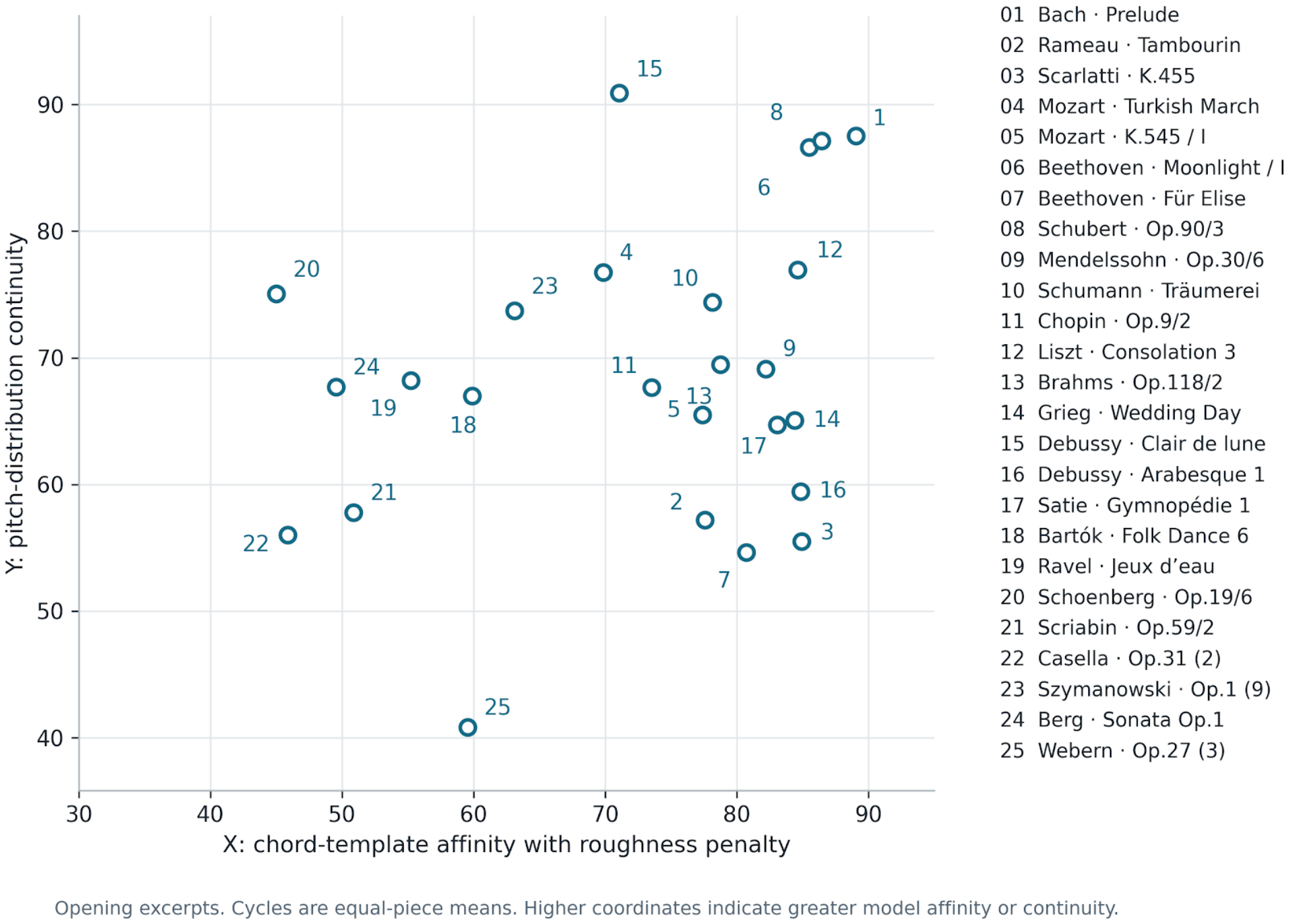

Figure 4. Harmonic affinity and pitch continuity distinguish 25 keyboard selections. All points use common descriptor definitions. X combines duration-weighted chord-template affinity with an interference penalty; Y measures multiscale continuity of aggregate pitch distributions. Excerpts include pickups and at least eight complete bars. Webern I extends through bar 14 (10.5 quarter notes) to support all scales and phases; movements II and III use eight bars. For Casella, Szymanowski and Webern, the coordinates are unweighted means across two, nine and three constituent excerpts, respectively. Supplementary Fig. S3 shows parameter sensitivity.

# Supplementary Information

# Designing for Sonic Beauty: Event-Conserving Sonification through Harmonic Optimization

Yuji Ikegaya[1,2,3,*]

[1] Graduate School of Pharmaceutical Sciences, The University of Tokyo, Tokyo 113-0033, Japan

[2] Center for Information and Neural Networks, National Institute of Information and Communications Technology, Suita City, Osaka, 565-0871, Japan

[3] Institute for AI and Beyond, The University of Tokyo, Tokyo 113-0033, Japan

[*]To whom correspondence should be addressed:
Yuji Ikegaya, Ph.D.
Laboratory of Chemical Pharmacology,
Graduate School of Pharmaceutical Sciences,
The University of Tokyo,
7-3-1 Hongo, Bunkyo-ku, Tokyo 113-0033, Japan
E-mail: yuji@ikegaya.jp

# Supplementary Methods: Keyboard repertoire and analysis scope

The design criterion is extended to existing keyboard music as an exploratory description of notated relationships. The purposive comparison comprises 25 selections, including Berg's Piano Sonata, Op.1, and all three movements of Webern's Variations, Op.27. Casella's Deux Contrastes, Szymanowski's Nine Preludes and Webern's Variations each count as one selection, summarized by equal-piece means over two, nine and three constituent excerpts, respectively. The 25 coordinates represent 36 opening excerpts and 4,379 positive-duration noteheads.

Sources include public LilyPond scores from Mutopia and Open Scores, the DCMLab encoding of Ravel's Jeux d'eau, the supplied Bartók edition, the Antoine Portes edition of Berg's Sonata, and a public Humdrum encoding of Webern's Variations. The source manifest records editions, provenance and reuse conditions. Excerpts include any pickup and at least eight complete numbered bars. Webern movement I extends through bar 14 (10.5 quarter notes), the shortest complete-bar extension supporting all four temporal scales at both phases; all other excerpts end after bar 8. The boundary is the beginning of the following bar, recovered from its first retained note's onset minus its within-bar position. Notes crossing the boundary are clipped; unexpanded ornaments and zero-duration grace notes are excluded.

Berg and Webern enter the comparison with the same descriptor definitions, parameter settings and permutation procedure as the other selections. Webern's three complete movements are additionally analyzed in the computational supplement, separately from the opening-excerpt comparison. The main coordinates consistently describe the declared opening intervals.

## Vertical descriptor: chord-template affinity

Represent each score event by its onset $a_i$ and duration $d_i$ in quarter-note units, and its MIDI pitch $p_i$. Let $T$ denote the excerpt endpoint in quarter-note units. An assumed release extension $r$ defines active absolute pitches and their pitch-class set:

$$P_r(t) = \{p_i : a_i \leq t < \min(T, a_i + d_i + r)\}, \qquad S_r(t) = \{p \bmod 12 : p \in P_r(t)\}. \tag{K1}$$

Repeated occurrences of the same absolute pitch contribute once. Release extension provides an adjustable score-domain overlap assumption. Eligible polyphonic time and its coverage are defined separately:

$$\Omega_r = \{t \in [0, T) : |P_r(t)| \geq 2\}, \qquad \gamma_r = |\Omega_r|/T. \tag{K2}$$

Let $H$ be the chord-set cost in main-text equation (8), and let $\rho(p,q)$ be the normalized interference lookup in the supplementary subsection “Numerical details of expression and interference”. The mean pair cost and duration-weighted chord cost are

$$R(P) = \binom{|P|}{2}^{-1} \sum_{\{p,q\} \subset P} \rho(p, q), \qquad \overline{H}_r = \frac{\int_{\Omega_r} H(S_r(t))\, dt}{|\Omega_r|}. \tag{K3}$$

Define $\bar{R}_r$ by the same duration average and map the combined cost to a readable coordinate:

$$X_r = 100 \exp[-(\overline{H}_r + 0.30\overline{R}_r)], \qquad X = X_{0.5}. \tag{K4}$$

Piecewise-constant integrands permit exact integration over sorted event boundaries. X is defined over eligible polyphonic time, with coverage reported alongside it; an excerpt with zero eligible duration receives an undefined value. The exponential maps lower cost to a higher, readable coordinate. X combines template affinity and an interference penalty, transferring H from onset histories in seconds to duration-bearing score notes in beats.

## Horizontal descriptor: pitch-distribution continuity

For each pitch p, let $I_p$ be the union of its written intervals, without release extension. Complete windows of width s and phase θ within the excerpt yield occupancy masses and normalized pitch distributions:

$$W_k^{s,\theta} = [(k+\theta)s, (k+\theta+1)s), \quad m_{k,p} = |I_p \cap W_k^{s,\theta}|, \quad \mu_k = \frac{\sum_p m_{k,p}\delta_p}{\sum_p m_{k,p}}. \tag{K5}$$

Silent windows have no distribution. Between neighboring nonsilent windows, nonnegative couplings Γ with prescribed marginals form Π. The cost uses the same convex leap penalty as event adjacency:

$$\mathcal{T}_\psi(\mu, \nu) = \min_{\Gamma \in \Pi(\mu,\nu)} \sum_{p,q} \Gamma_{pq} \psi(|p-q|), \qquad \psi(d) = \frac{d}{12} + \frac{1}{2}\left(\frac{[d-7]_+}{12}\right)^2. \tag{K6}$$

In one pitch dimension, monotone coupling minimizes this convex displacement cost, the standard one-dimensional optimal-transport result [1, 2]. With quantile functions Q, the implementation matches sorted masses equivalently through

$$\mathcal{T}_\psi(\mu, \nu) = \int_0^1 \psi\big(|Q_\mu(z) - Q_\nu(z)|\big)\, dz. \tag{K7}$$

Let $K_{s,\theta}$ index eligible adjacent-window pairs. Mean motion is averaged over two phases, then four temporal scales:

$$M_{s,\theta} = \frac{1}{|\mathcal{K}_{s,\theta}|} \sum_{k \in \mathcal{K}_{s,\theta}} \mathcal{T}_\psi(\mu_k, \mu_{k+1}), \qquad M_s = \frac{M_{s,0} + M_{s,1/2}}{2}. \tag{K8}$$

$$M = \frac{1}{4} \sum_{s \in \{0.5,1,2,4\}} M_s, \qquad Y = 100e^{-M}. \tag{K9}$$

Every register contributes, including inner parts, through its pitch occupancy. Y therefore describes continuity of aggregate pitch distributions across time. All displayed scales and movements have defined eligible-pair sets; a missing component is reported explicitly. Geometric voice-leading approaches provide related formal motivation [3, 4, 5], while this distributional representation enables a common calculation across different score textures.

## Sensitivity and pitch-permutation controls

Supplementary Figure S3 displays X ranges across release extensions $r = 0, 0.25, 0.5$ and 1 quarter note, and Y ranges across the four phase-averaged scale coordinates $100 \exp(-Ms)$. Cycle coordinates are equal-piece means after exponentiation; lower and upper sensitivity endpoints are averaged across constituents. These ranges quantify response to the specified parameter choices.

For 99 seeded controls per excerpt, notehead pitches are permuted while onsets and durations remain fixed. The control retains the notehead pitch histogram and temporal notehead pattern while reorganizing pitch-duration associations, chords, occupancy and voices. Cycle constituents are shuffled separately and averaged. This score-domain control complements the stable-category permutations used for sonification. For coordinate Z in {X,Y}, the reported contrast is

$$\Delta Z_j = Z_j - \frac{1}{B} \sum_{b=1}^{B} Z_j^{(b)}, \qquad B = 99. \tag{K10}$$

The supplement also gives conditional upper-tail Monte Carlo fractions:

$$\widehat{p}_j^Z = \frac{1 + \sum_{b=1}^{B} \mathbf{1}\{Z_j^{(b)} \geq Z_j\}}{B + 1}. \tag{K11}$$

These within-excerpt contrasts reveal how each descriptor responds to the placement of a fixed inventory of notehead pitches. The common weights are specified independently of composer labels, historical periods and participant responses, making the repertoire analysis a transparent application of the design criterion.

## Supplementary Results: Two-axis comparison of keyboard excerpts

The 25-selection map separates two dimensions of musical organization. X ranges from 45.00 to 89.04 and Y from 40.82 to 90.90, with harmonic coverage from 0.581 to 1.000. Their descriptive Spearman correlation of 0.220 shows that strong chord-template affinity and smooth aggregate pitch motion can occur in different combinations (main-text Figure 4; Supplementary Table S1).

Bach’s Prelude BWV 846 (89.04, 87.54) and Beethoven’s Moonlight first movement (85.50, 86.61) combine strong template affinity with stable pitch distributions in their openings. Chopin’s Nocturne Op.9 No.2, the only Chopin nocturne included, receives (73.54, 67.65). Debussy’s Clair de lune has the largest Y (90.90) with moderate X (71.06), while Schoenberg’s Op.19 No.6 combines low X (45.00) with Y = 75.06. The contrast makes a useful musical distinction visible: a chromatic sustained texture can depart from the chord vocabulary while maintaining aggregate continuity. Berg’s Sonata receives (49.55, 67.69), and the equal-movement opening summary of Webern’s Variations receives (59.54, 40.82).

## Comparison with shuffled note pitches

In the original scores, X exceeds the mean of the shuffled controls in 20 of the 25 selections, and Y does so in 22 (Supplementary Figure S4). Exceptions illuminate the descriptors’ musical preferences. Bartók’s Dance No.6 and Schoenberg’s Op.19 No.6 have lower original X than their shuffle means; Mozart’s K.545 opening, Casella’s cycle summary and Webern’s movement summary fall below on both axes. Berg’s opening exceeds both shuffle means. These responses reveal where composed pitch placement reinforces the selected criteria and where a composition pursues other forms of organization.

Several chromatic selections occupy the lower-X region, making the dictionary’s preference for tonal chord families visible. Alongside the weak X–Y correlation and shuffle exceptions, this turns the map into an interpretable portrait of the harmonic vocabulary. Common criteria distinguish contrasting compositional strategies across the selected openings, including combinations of low template affinity and high continuity.

## Supplementary Methods: Numerical details of expression and interference

For reproducibility, the base velocity is formed from the following components. Let $zk$ be the robust standardization of log(1 + smoothed event density), with a Gaussian kernel of standard deviation 1.5 s sampled every 20 ms over ±6 s. The center is the median; the denominator is the larger of 0.1 and 1.4826 times the median absolute deviation; $zk$ is clipped to $[-2,2]$. Let $fc,k$ denote a slow phrase curve, $qk$ correlated touch, $bc$ a uniform category bias on $[-1,1]$, $rk$ recovery, $Bk$ a burst measure, $Gk$ a register measure and $Lk$ a binary foreground indicator.

$$
\begin{aligned}
\widetilde{V}_k &= 71 + 7z_k + 4f_{c,k} + 2.2q_k + 2b_{c_k} + 7r_k \\
&\quad -2.4B_k - 3G_k + 6L_k - 2, \\
V_k^{(0)} &= \mathrm{clip}_{[38,104]}(\mathrm{round}\,\widetilde{V}_k).
\end{aligned}
\tag{S1}
$$

$$
\begin{aligned}
f_{c,k} &= 0.65\sin(2\pi u_k/11.3) + 0.35\sin(2\pi u_k/19.7 + 0.8), \\
q_e^{\mathrm{raw}} &= 0.85q_{e-1}^{\mathrm{raw}} + \sqrt{1 - 0.85^2}\epsilon_e, \qquad q_e = \mathrm{clip}_{[-2,2]}\, q_e^{\mathrm{raw}}.
\end{aligned}
\tag{S2}
$$

Touch is generated separately within each category from independent standard-normal innovations $\varepsilon$, with initial state zero. The raw autoregressive state, rather than its clipped value, enters the next update. Recovery is $1 - \exp(-\Delta/0.55) - 0.6$, where $\Delta$ is the interval from the preceding same-category onset and is infinite for its first event. The burst measure is $\log_2(\max(1,n))$, where $n$ counts all events from $u - 0.12$ through $u$ inclusively. The register measure is $[48 - p]+/24 + [p - 84]+/24$.

For each half-open 45 ms bin, the foreground event maximizes the pre-accent velocity with its register penalty removed; ties follow the stable input order. It receives +4 and other events receive −2, represented by $6L - 2$ above. The memory attenuation in the main Methods subsection “Event-conserving expressive dynamics” is applied after the base velocity has been rounded and clipped. The final entrance multiplier is defined by $y = \mathrm{clip}(u/3,0,1)$ and $E(u) = 0.65 + 0.35y^2(3 - 2y)$; softened velocity is multiplied by $E$, rounded and clipped again to 18–78.

The stereo lane is $\mathrm{round}(14(p - 21)/87)$. Lane indices 0–14 are assigned to MIDI channels excluding channel 10 in one-based notation. Controller pan is $\mathrm{round}(18 + 91 \times \mathrm{lane}/14)$. In audio rendering, the recorded left and right channels are multiplied by $\sqrt{2}\cos(\pi q/2)$ and $\sqrt{2}\sin(\pi q/2)$, respectively, where q is the pan controller divided by 127.

The interference lookup uses fundamental frequency $f_p = 440 \times 2^{((p - 69)/12)}$ Hz and six partials per pitch. For absolute pitches p and q, its unnormalized value is:

$$
\begin{aligned}
\widetilde{R}(p,q) &= \sum_{j=1}^{6}\sum_{k=1}^{6} \frac{e^{-3.5x_{jk}} - e^{-5.75x_{jk}}}{(jk)^{1.4}}, \\
x_{jk} &= \frac{0.24|jf_p - kf_q|}{0.021\min(jf_p, kf_q) + 19}.
\end{aligned} \tag{S3}
$$

The table is divided by its maximum over the 88-key palette, and diagonal entries are set to zero. An active configuration uses the mean over its unordered category pairs, or zero with fewer than two categories. Octave-related absolute pitches remain distinct here even when the chord-set term collapses them to one pitch class. All coefficients were fixed as design parameters before the listening comparison.

## Supplementary Note: Preservation and symmetry

For the structural identity in the main Methods subsection “Structural preservation and conditional recovery”, injectivity of $\varphi$ and strict monotonicity of h make the mapping from event locations in E to onset–pitch locations bijective, including multiplicities. Applying the inverse to each occurrence proves symbolic recovery. Subtracting transformed times gives $h(t_j) - h(t_i) = (t_j - t_i)/v$; dividing two nonzero intervals proves ratio preservation. Nearest-tick rounding contributes at most $\delta/2$ playback seconds, which becomes $v\delta/2$ in source units.

A pitch-class transposition rotates every set and template by the same number of semitones modulo 12. Set cardinalities and mismatch counts remain unchanged. Closure of the vocabulary under all rotations, with rotation-consistent priors, makes H invariant. In the full objective, finite keyboard boundaries, register penalties and frequency-dependent interference select absolute placement and break this symmetry. Consistent category renaming transports the mathematical solution set; individual finite-search outcomes additionally depend on the search path.

If $\pi H_1(M) = \pi M$ and $\pi H_2(M') = \pi M'$ for every admissible input, substituting $M' = H_1(M)$ proves closure of expressive transformations under composition. Acoustic checks for clipping, masking and loudness remain separate from this structural identity and are applied to the composed renderer.

## Supplementary Note: Exact score aggregation and transport guarantees

Let $b_0 < \cdots < b_L$ collect all note onsets, extended offsets and excerpt boundaries; let $I_r$ index eligible intervals with at least two distinct pitches. The exact duration average is

$$
\overline{H}_r = \frac{\sum_{l \in \mathcal{I}_r} (b_{l+1} - b_l) H(S_r(b_l))}{\sum_{l \in \mathcal{I}_r} (b_{l+1} - b_l)}. \tag{C1}
$$

Half-open intervals resolve simultaneous attacks and releases consistently. For a selection of m constituent pieces, the aggregation is

$$(X_{\text{selection}}, Y_{\text{selection}}) = \frac{1}{m} \sum_{j=1}^{m} (X_j, Y_j). \tag{C2}$$

Averaging after exponentiation differs from exponentiating an average cost. The supplemental event tables, extraction manifest and parameters make this convention reproducible. Recalculation from those events reproduces all 25 coordinate pairs and the 99-control summaries to floating-point tolerance.

Convex displacement cost on an ordered pitch axis satisfies the uncrossing inequality: for $p \leq p'$ and $q \leq q'$,

$$\psi(|p - q|) + \psi(|p' - q'|) \leq \psi(|p - q'|) + \psi(|p' - q|). \tag{C3}$$

Moving crossed transport mass onto ordered pairs preserves marginals and weakly decreases cost. Repeated uncrossing yields the quantile coupling in the supplementary subsection “Horizontal descriptor: pitch-distribution continuity”. Independent comparisons with a general linear-programming transport solver agree to numerical precision. Equal adjacent distributions have equal quantile functions almost everywhere and zero cost, precisely characterizing the aggregate continuity measured by Y.

## Supplementary References

[1] Villani, C. *Optimal Transport: Old and New* (Springer, 2009).

[2] Peyré, G. & Cuturi, M. Computational optimal transport: with applications to data science. *Found. Trends Mach. Learn.* **11,** 355–607 (2019).

[3] Tymoczko, D. The geometry of musical chords. *Science* **313,** 72–74 (2006).

[4] Tymoczko, D. *A Geometry of Music: Harmony and Counterpoint in the Extended Common Practice* (Oxford University Press, 2011).

[5] Callender, C., Quinn, I. & Tymoczko, D. Generalized voice-leading spaces. *Science* **320,** 346–348 (2008).

**Supplementary Table S1. Chord-affinity and pitch-continuity coordinates for opening excerpts from 25 keyboard selections.**

| No. | Composer and selection | X | Y |
| --- | --- | --- | --- |
| 1 | Bach: Prelude BWV 846 | 89.04 | 87.54 |
| 2 | Rameau: Tambourin | 77.57 | 57.19 |
| 3 | Scarlatti: Sonata K.455 | 84.92 | 55.50 |
| 4 | Mozart: Turkish March | 69.85 | 76.75 |
| 5 | Mozart: Sonata K.545 / I | 77.38 | 65.52 |
| 6 | Beethoven: Moonlight / I | 85.50 | 86.61 |
| 7 | Beethoven: Für Elise | 80.70 | 54.63 |
| 8 | Schubert: Impromptu Op.90/3 | 86.44 | 87.12 |
| 9 | Mendelssohn: Venetian Boat Song Op.30/6 | 82.20 | 69.12 |
| 10 | Schumann: Träumerei | 78.16 | 74.37 |
| 11 | Chopin: Nocturne Op.9/2 | 73.54 | 67.65 |
| 12 | Liszt: Consolation No.3 | 84.62 | 76.93 |
| 13 | Brahms: Intermezzo Op.118/2 | 78.76 | 69.47 |
| 14 | Grieg: Wedding Day at Troldhaugen | 84.39 | 65.05 |
| 15 | Debussy: Clair de lune | 71.06 | 90.90 |
| 16 | Debussy: Arabesque No.1 | 84.85 | 59.45 |
| 17 | Satie: Gymnopédie No.1 | 83.06 | 64.71 |
| 18 | Bartók: Romanian Folk Dances No.6 | 59.89 | 67.01 |
| 19 | Ravel: Jeux d’eau | 55.24 | 68.19 |
| 20 | Schoenberg: Op.19 No.6 | 45.00 | 75.06 |
| 21 | Scriabin: Prelude Op.59 No.2 | 50.89 | 57.80 |
| 22 | Casella: Deux Contrastes Op.31 | 45.88 | 56.04 |
| 23 | Szymanowski: Nine Preludes Op.1 | 63.12 | 73.72 |
| 24 | Berg: Piano Sonata Op.1 | 49.55 | 67.69 |
| 25 | Webern: Variations Op.27, I–III | 59.54 | 40.82 |

Excerpts include pickups where present and bars 1–8, except Webern I, which extends through bar 14 to support all temporal scales and phases. For Casella, Szymanowski and Webern, the coordinates are unweighted means across two, nine and three constituent excerpts, respectively. X denotes chord-template affinity with a roughness penalty; Y denotes pitch-distribution continuity. All 25 selections use the same descriptor definitions.

## Supplementary Methods: Optional temporal-context selection

The software includes a five-descriptor medoid procedure for preparing a temporal context. Candidate contexts are described by event rate, inter-event interval variation, binned-count variation, category entropy and divergence from the record-wide category distribution. Within-record midrank normalization gives the descriptors comparable influence. The Euclidean medoid minimizes mean distance to the other observed candidates, with the earliest candidate resolving a tie. Representativeness is therefore defined relative to these five features. The lower median event in the selected context supplies a fixed anchor for auditory-load scaling. This input-preparation option is separate from the fixed-excerpt listening comparison described in the main Methods subsection “Blinded listening comparison”.

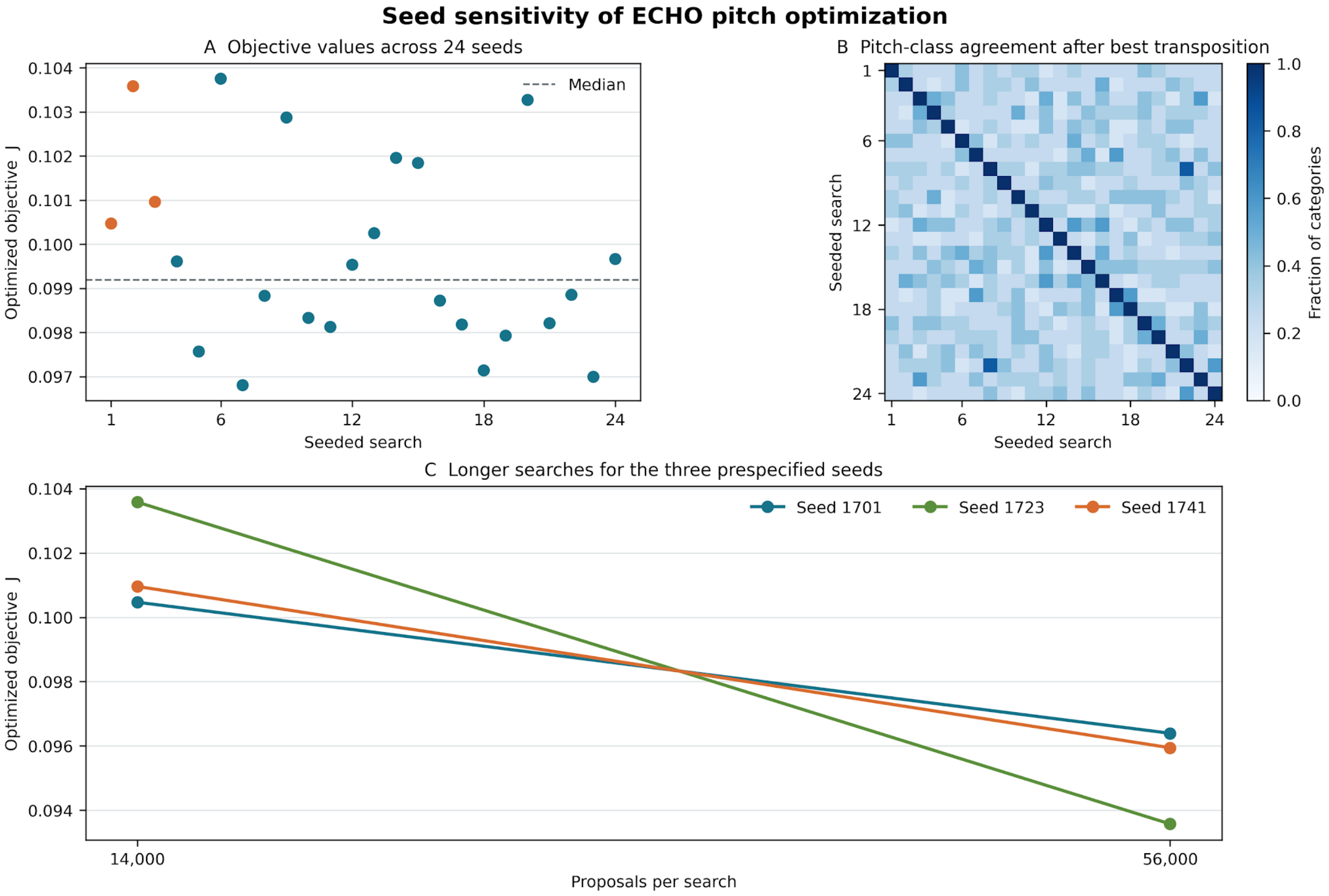

Supplementary Figure S1. Similar objective values accompany diverse pitch maps. The public synthetic example contains 579 events and 12 categories. (A) Optimized $J$ from 24 independent seeds with 14,000 proposals each; orange points mark the three prespecified seeds and the dashed line is the median. (B) Pairwise pitch-class agreement maximized over common transpositions; the diagonal shows self-agreement. (C) Separate runs for the three prespecified seeds under 14,000- and 56,000-proposal schedules. Modest objective variation, substantial mapping diversity and lower values with larger search budgets characterize this computational pilot.

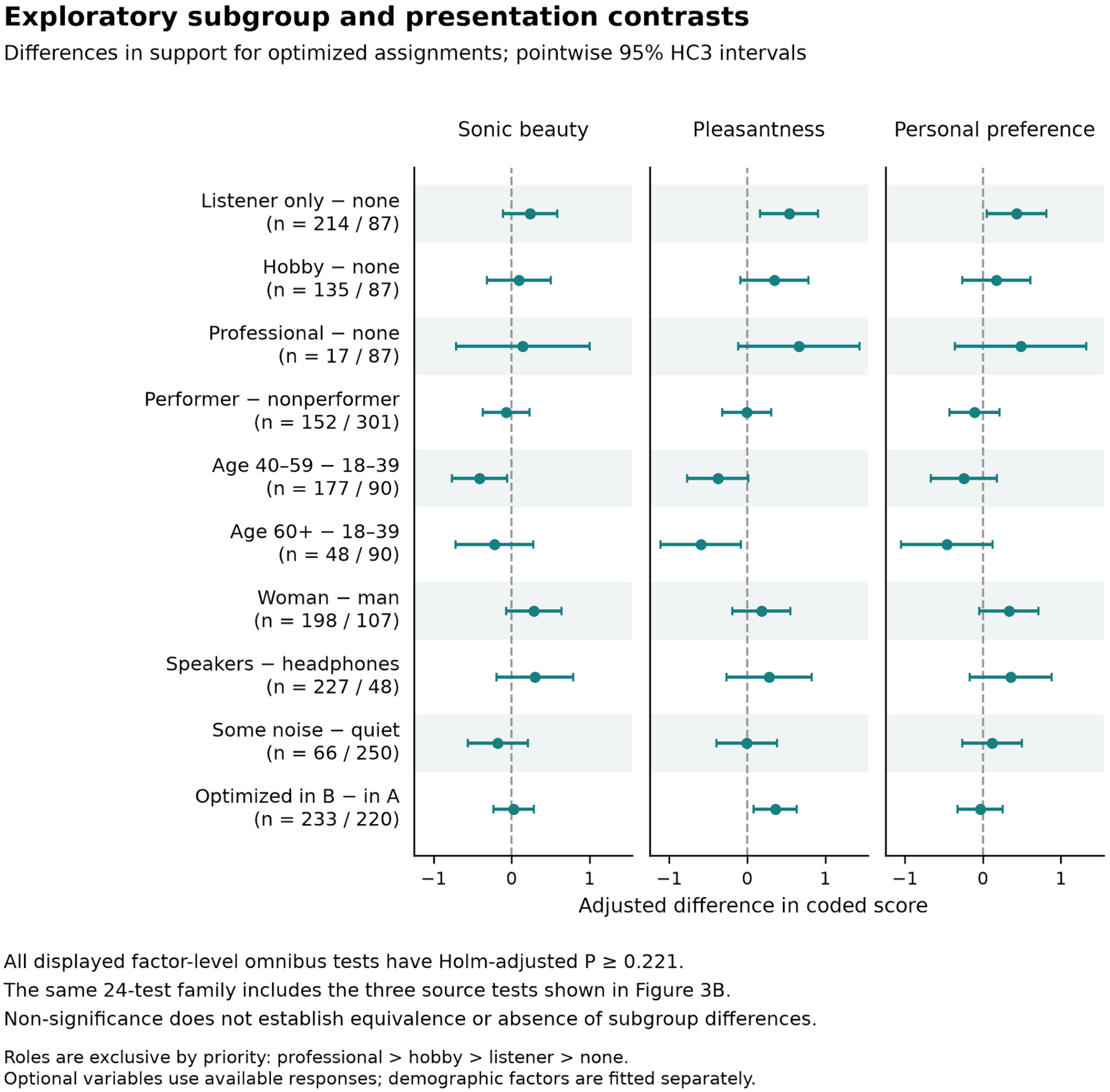

Supplementary Figure S2. Exploratory subgroup and presentation contrasts. Points show adjusted differences in coded optimization support; bars are pointwise 95% HC3 intervals. Each background factor is fitted separately with source-specific A/B and random-variant adjustment. The placement contrast averages sources equally. Musical-role categories are exclusive by priority; performer status is a separate overlapping classification. Optional-variable comparisons use the displayed available-response counts. All displayed factor-level omnibus tests have Holm-adjusted $p \geq 0.221$ within the 24-test family shared with main-text Figure 3B. Adjusted inference uses these omnibus tests; pointwise intervals describe estimation precision.

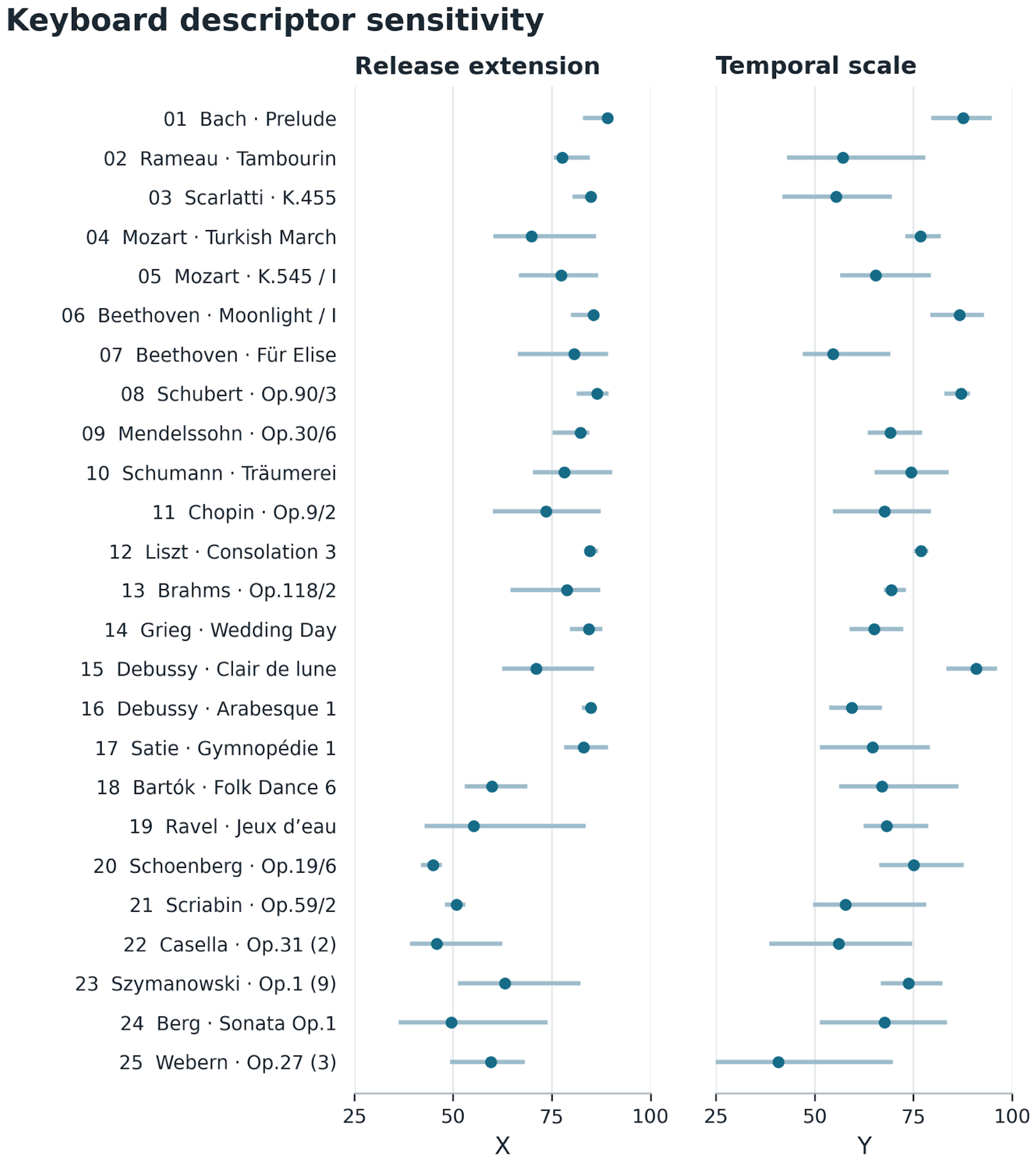

Supplementary Figure S3. Sensitivity to release and temporal scale. Left: X ranges over release extensions of 0, 0.25, 0.5 and 1 quarter note. Right: Y ranges over four phase-averaged scale coordinates at 0.5, 1, 2 and 4 quarter notes. Points mark the main coordinates. Cycle endpoints average constituent lower and upper endpoints, potentially combining different extremizing parameters across pieces. Bars describe specified parameter variations rather than sampling uncertainty.

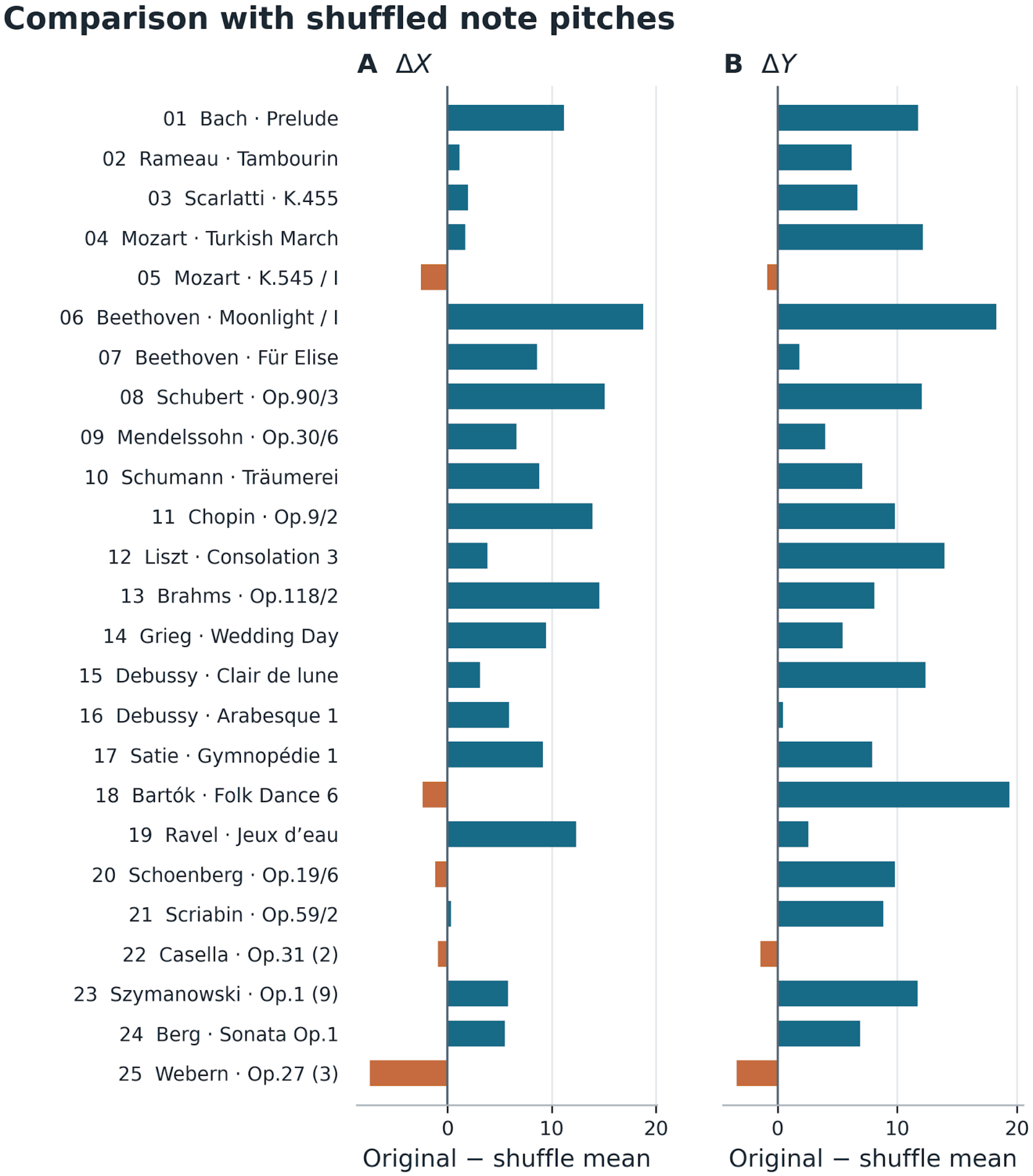

Supplementary Figure S4. Original pitch organization compared with shuffled controls. Differences are original minus mean shuffled coordinate for all 25 selections. Each excerpt has 99 seeded notehead-pitch permutations preserving the pitch histogram, onsets and durations while reorganizing pitch placement. Cycle constituents are shuffled independently and averaged equally. Original X exceeds the control mean in 20 selections and original Y in 22; exceptions identify musical organizations diverging from the criteria. Full coordinates and conditional Monte Carlo fractions accompany the computational data.